\pdfoutput=1  %
\documentclass[12pt]{article}
\usepackage[paperwidth=612bp,paperheight=792bp,left=77.6bp,textwidth=16cm,%
  top=107.44bp,textheight=21cm,nohead,footskip=29.78bp,nomarginpar]{geometry}
\usepackage{amsmath,amssymb}
\usepackage[T1]{fontenc}
\usepackage{tgtermes}   %
\DeclareSymbolFont{legacymaths}{OT1}{cmr}{m}{n}
\SetSymbolFont{legacymaths}{bold}{OT1}{cmr}{bx}{n}
\DeclareMathAccent{\acute}{\mathalpha}{legacymaths}{19}
\DeclareMathAccent{\grave}{\mathalpha}{legacymaths}{18}
\DeclareMathAccent{\ddot}{\mathalpha}{legacymaths}{127}
\DeclareMathAccent{\tilde}{\mathalpha}{legacymaths}{126}
\DeclareMathAccent{\bar}{\mathalpha}{legacymaths}{22}
\DeclareMathAccent{\breve}{\mathalpha}{legacymaths}{21}
\DeclareMathAccent{\check}{\mathalpha}{legacymaths}{20}
\DeclareMathAccent{\hat}{\mathalpha}{legacymaths}{94}
\DeclareMathAccent{\dot}{\mathalpha}{legacymaths}{95}
\DeclareMathAccent{\mathring}{\mathalpha}{legacymaths}{23}
\DeclareMathSymbol{!}{\mathclose}{legacymaths}{33}
\DeclareMathSymbol{:}{\mathrel}{legacymaths}{58}
\DeclareMathSymbol{;}{\mathpunct}{legacymaths}{59}
\DeclareMathSymbol{?}{\mathclose}{legacymaths}{63}
\DeclareMathSymbol{0}{\mathalpha}{legacymaths}{`0}
\DeclareMathSymbol{1}{\mathalpha}{legacymaths}{`1}
\DeclareMathSymbol{2}{\mathalpha}{legacymaths}{`2}
\DeclareMathSymbol{3}{\mathalpha}{legacymaths}{`3}
\DeclareMathSymbol{4}{\mathalpha}{legacymaths}{`4}
\DeclareMathSymbol{5}{\mathalpha}{legacymaths}{`5}
\DeclareMathSymbol{6}{\mathalpha}{legacymaths}{`6}
\DeclareMathSymbol{7}{\mathalpha}{legacymaths}{`7}
\DeclareMathSymbol{8}{\mathalpha}{legacymaths}{`8}
\DeclareMathSymbol{9}{\mathalpha}{legacymaths}{`9}
\DeclareMathSymbol{\Gamma}{\mathalpha}{legacymaths}{0}
\DeclareMathSymbol{\Delta}{\mathalpha}{legacymaths}{1}
\DeclareMathSymbol{\Theta}{\mathalpha}{legacymaths}{2}
\DeclareMathSymbol{\Lambda}{\mathalpha}{legacymaths}{3}
\DeclareMathSymbol{\Xi}{\mathalpha}{legacymaths}{4}
\DeclareMathSymbol{\Pi}{\mathalpha}{legacymaths}{5}
\DeclareMathSymbol{\Sigma}{\mathalpha}{legacymaths}{6}
\DeclareMathSymbol{\Upsilon}{\mathalpha}{legacymaths}{7}
\DeclareMathSymbol{\Phi}{\mathalpha}{legacymaths}{8}
\DeclareMathSymbol{\Psi}{\mathalpha}{legacymaths}{9}
\DeclareMathSymbol{\Omega}{\mathalpha}{legacymaths}{10}
\DeclareMathSymbol{+}{\mathbin}{legacymaths}{43}
\DeclareMathSymbol{=}{\mathrel}{legacymaths}{61}
\DeclareMathDelimiter{(}{\mathopen}{legacymaths}{40}{largesymbols}{0}
\DeclareMathDelimiter{)}{\mathclose}{legacymaths}{41}{largesymbols}{1}
\DeclareMathDelimiter{[}{\mathopen}{legacymaths}{91}{largesymbols}{2}
\DeclareMathDelimiter{]}{\mathclose}{legacymaths}{93}{largesymbols}{3}
\DeclareMathDelimiter{/}{\mathord}{legacymaths}{47}{largesymbols}{14}
\DeclareMathSymbol{\mathdollar}{\mathord}{legacymaths}{36}
\DeclareSymbolFont{operators}{T1}{qtm}{m}{n}
\SetSymbolFont{operators}{normal}{T1}{qtm}{m}{n}
\DeclareSymbolFontAlphabet\mathrm{operators}
\SetMathAlphabet\mathit{normal}{T1}{qtm}{m}{it}
\SetMathAlphabet\mathbf{normal}{T1}{qtm}{bx}{n}
\SetSymbolFont{operators}{bold}{T1}{qtm}{bx}{n}
\SetMathAlphabet\mathit{bold}{T1}{qtm}{bx}{it}
\makeatletter
\def\fsp@qtm{qtm}
\AddToHook{selectfont}{\ifx\f@family\fsp@qtm
  \fontdimen4\font=\dimexpr\fontdimen2\font/3\relax \fontdimen7\font=\fontdimen4}
\makeatother
\usepackage{newunicodechar}
\newunicodechar{−}{\textminus}
\newunicodechar{²}{\textsuperscript{2}}
\newunicodechar{÷}{\textdiv}
\usepackage{xcolor,booktabs,needspace,graphicx,array,calc,longtable,url}
\usepackage{pifont,newunicodechar}
\newunicodechar{①}{\ding{172}}\newunicodechar{②}{\ding{173}}\newunicodechar{③}{\ding{174}}
\definecolor{red}{rgb}{1,0,0}

\selectfont
\makeatletter
\renewcommand\section{\@startsection{section}{1}{\z@}{-18.8pt}{12.3pt}{\normalfont\Large\bfseries\linespread{1}\selectfont}}
\renewcommand\subsection{\@startsection{subsection}{2}{\z@}{-17.5pt}{8pt}{\normalfont\large\bfseries\linespread{1}\selectfont}}
\makeatother

\newcommand{\PTvskip}{24.0pt}\newcommand{\PAuvskip}{17.9pt}\newcommand{\PAfvskip}{-0.9pt}
\newcommand{\PCvskip}{21.4pt}\newcommand{\PBvskip}{26pt}
\newenvironment{PTitle}{\par\vspace*{\PTvskip}\begingroup\centering\LARGE\linespread{1}\selectfont}{\par\endgroup}
\newenvironment{PAuthor}{\par\vskip\PAuvskip\begingroup\centering\large\linespread{1}\selectfont}{\par\endgroup}
\newenvironment{PAffil}{\par\vskip\PAfvskip\begingroup\centering\normalsize\linespread{1}\selectfont}{\par\endgroup}
\newenvironment{PCorr}{\par\vskip\PCvskip\begingroup\centering\normalsize\linespread{1}\selectfont}{\par\endgroup}
\newenvironment{PAbstract}{\par\vskip\PBvskip\begingroup\leftskip=29.4pt\rightskip=29.4pt\parindent=0pt\bfseries}{\par\endgroup}

\newenvironment{FigCaption}{\par\vskip 4pt\begingroup\small\selectfont\noindent}{\par\endgroup}
\usepackage{afterpage}
\newcommand{\FigFlowEnd}{\par\ifdim\dimexpr\pagegoal-\pagetotal\relax<170pt\clearpage\else\vskip 22pt\fi}

\newenvironment{TabCaption}{\par\vskip 8pt\begingroup\small\selectfont\setlength{\parindent}{0pt}\noindent\nopagebreak}{\par\endgroup\nopagebreak\vskip 6pt}
\newenvironment{TabNote}{\par\vskip 4pt\begingroup\small\selectfont\setlength{\parindent}{0pt}\noindent}{\par\endgroup\vskip 10pt}

\newenvironment{refs}{\begin{list}{}{\setlength{\leftmargin}{20.9bp}\setlength{\labelwidth}{15bp}%
  \setlength{\labelsep}{5.9bp}\setlength{\itemsep}{9.85pt}\setlength{\parsep}{0pt}\setlength{\topsep}{0pt}%
  \setlength{\partopsep}{0pt}\setlength{\itemindent}{0pt}\setlength{\listparindent}{0pt}}\raggedright\setlength{\parindent}{0pt}}{\end{list}}
\newcommand{\refitem}[1]{\item[\hfill #1.]}

\allowdisplaybreaks[0]
\begin{document}

\begin{PTitle}

Machine learning for analog IC design:\\
a label-free neural operator\\
trained on electrostatic energy

\end{PTitle}

\begin{PAuthor}

Chengcheng Qian, Gang Wang, Lutianze Xu, Xue Feng*

\end{PAuthor}

\begin{PAffil}

AML, Department of Engineering Mechanics, Tsinghua University\\
National Key Laboratory of Flexible Electronics Technology, Tsinghua
University

\end{PAffil}

\begin{PCorr}

*Corresponding author. Email: fengxue@tsinghua.edu.cn

\end{PCorr}

\begin{PAbstract}

In analog integrated-circuit design, post-layout simulation decides
whether a tape-out succeeds, and its credibility depends on whether the
parasitic effects introduced by the layout are accurately captured and
corrected. Especially at critical nodes storing and transferring charge,
parasitic capacitance severely degrades electrical performance. Accurate
extraction of parasitic capacitance relies on precise but slow field
solvers. Learning-based extractors try to speed this up but face three
bottlenecks: laborious label generation, predictions without error
guarantees and missing physical constraints. When post-layout simulation
misses its targets, the designer still has to turn the electrical
results back into layout changes by experience, caught in a
trial-and-error loop of layout drawing, parasitic extraction,
post-layout simulation and layout revision. The inefficiency of this
loop comes not only from the cost of each extraction or simulation but
above all from the cross-language translation that recurs within it. The
same three-dimensional structure is described in turn in the languages
of geometry, rules, electrical quantities and the
engineer\textquotesingle s experience, and every crossing of a language
boundary costs both time and information. To address this, our central
idea is to remove the translation from the loop rather than merely to
speed up any single stage. We unify geometry, rules, materials and the
equations of electrostatics under a single language, the electrostatic
energy: the potential is found by minimizing this energy, and its
minimum gives the capacitance. On this basis, a neural operator learns
the minimization without labels, so that one energy functional serves at
once as the training loss, the capacitance readout and the layout
gradient, which brings gains in both speed and generalization. On the
CapBench benchmark in the SkyWater 130 nm and NanGate 45 nm
technologies, the total-capacitance error of the operator is about
0.9\%, lower than the 1.75\%--3.86\% of supervised models trained on all
labels and comparable to the disagreement between field solvers. The
method applies unchanged to unlabeled real layouts, where on held-out
designs its readout of total capacitance is only 1.3\% above the
same-mesh finite-element solution. Within the post-layout loop, the
method adjusts the routing of the capacitor array in an open-source
analog-to-digital converter along the energy gradient given by the
operator, and the ratio deviation of the most significant capacitor
falls from 0.34\% to 0.08\%.

\end{PAbstract}

\section{Introduction}

The fate of an analog integrated circuit is often sealed by post-layout
simulation well before tape-out, and whether that simulation can be
trusted depends on whether the parasitic effects of the layout are
accurately captured and corrected. Once a carefully designed schematic
is drawn as a layout, its wires and devices acquire capacitances and
resistances beyond the design, which limit bandwidth, lower gain, add
noise, and cause crosstalk and mismatch (\emph{1}). Parasitic
capacitance is the most troublesome of these, since at critical nodes
that store and transfer charge, a small deviation directly degrades the
precision of the circuit. Yet these parasitics are known only after the
layout is finished, which locks the designer into a trial-and-error loop
of layout drawing, parasitic extraction, post-layout simulation and
layout revision (Fig. 1a). The cost of this loop lies not only in the
time each round of extraction and simulation takes, but above all in the
way the same three-dimensional structure is translated again and again
from one language into another. It begins as geometry in the layout,
becomes a parasitic netlist through the extraction rules and a few
electrical metrics through circuit simulation, and finally passes into
the engineer\textquotesingle s experience to come back as a change to
the layout. With each change of language part of the information is
lost, so that the netlist keeps only the values of the capacitances, the
metrics keep only the behavior of the circuit, and which polygon should
move to change them is recorded nowhere. The designer is left to guess
from experience, and every guess means running the whole chain again.

\afterpage{\clearpage\begingroup\parindent=0pt
\noindent\makebox[\linewidth][c]{\includegraphics[width=6.299in,height=4.409in]{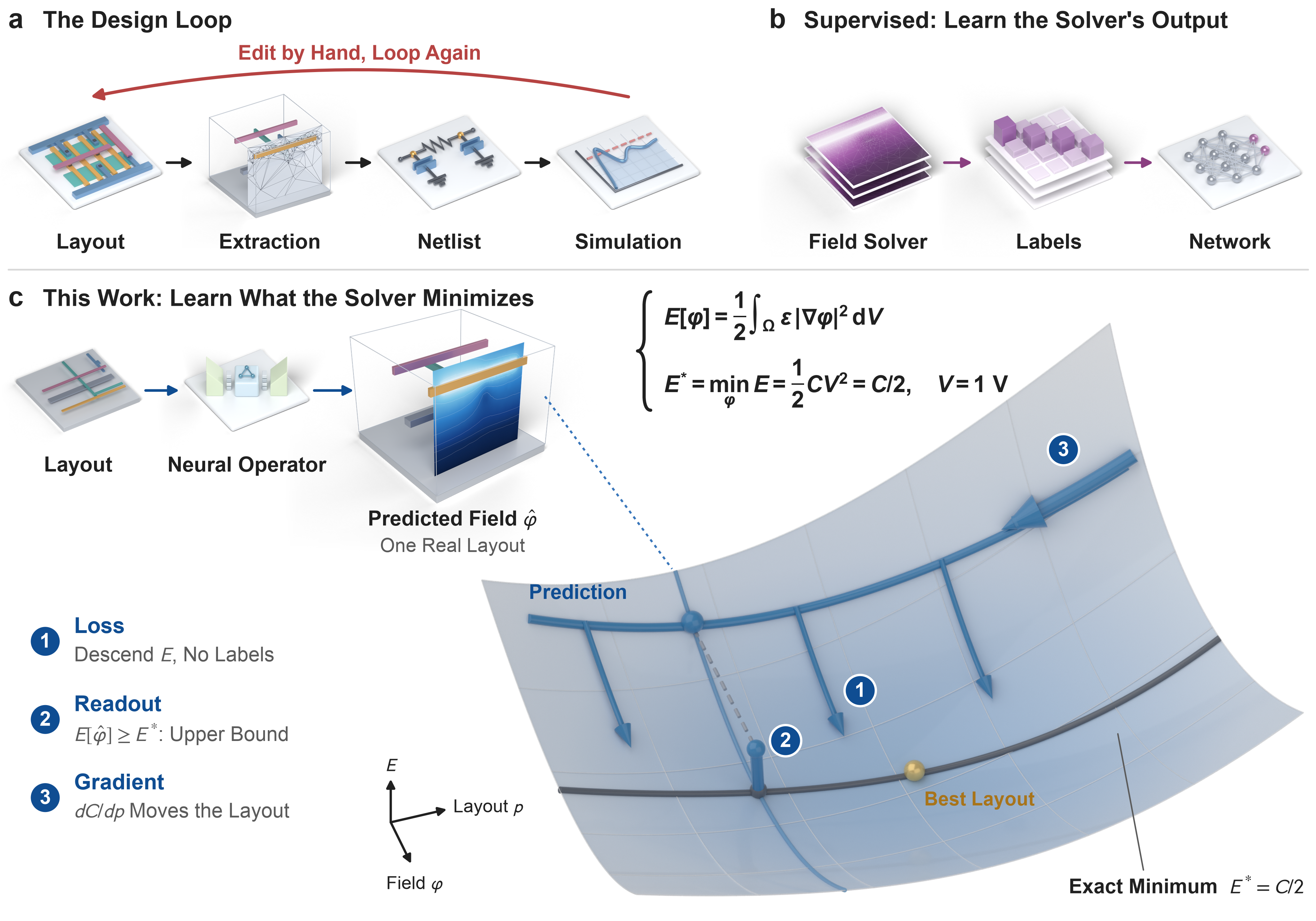}}\par\vskip 4pt

\begin{FigCaption}

Figure 1: \textbf{Learning what the solver outputs versus learning the
energy that the solver minimizes.} \textbf{(a)} The post-layout design
loop. The designer draws the layout, a field solver extracts the
parasitics and circuit simulation returns the metrics, and when a
specification is missed the layout is revised by experience and the
whole chain is run again. \textbf{(b)} The supervised route. A network
imitates the capacitances computed by a field solver, which needs
labels, carries no error guarantee and leaves the change of capacitance
with the layout untrained. \textbf{(c)} The route taken in this work.
The surface is the electrostatic energy \(E\), with the trial field
\(\varphi\) along one direction and the layout \(p\) along the other.
For each layout, the lowest point of the energy along \(\varphi\) is the
true field, the height \(E^{*}\) of the valley floor equals half the
capacitance for an excitation of 1 V, and the blue line is the
prediction of the operator. As a loss ①, training lowers the energy
along \(\varphi\) and needs no labels. As a readout ②, the total
capacitance read out is an upper bound. As a gradient ③, the slope of
the energy along \(p\) gives \(\mathrm{d}C/\mathrm{d}p\), and the gold
dot marks the layout of lowest capacitance. Panels (a) and (b) are
schematic, and the predicted potential in (c) is taken from a real test
window.

\end{FigCaption}
\endgroup\FigFlowEnd}

Full-chip extraction of parasitic capacitance is dominated by pattern
matching, in which the tool looks up the capacitance of each geometric
pattern in pre-built tables or empirical formulas (\emph{2}), and these
tables and formulas are pre-characterized with a field solver (\emph{3,
4}). Where higher accuracy is required, as for critical nets and analog
blocks, field solvers such as RWCap (\emph{5}) and Raphael (\emph{3})
compute the field directly (\emph{4, 6}). The field solver is thus the
source of accuracy for the whole extraction chain, and it is where this
work begins.

Breaking this translation requires the extraction stage to deliver both
the capacitance values and their gradient with respect to the layout. On
a public benchmark, a field solver takes seconds to hours for a single
window (a small three-dimensional region cut from the layout) (\emph{7})
and usually returns only the capacitance values, with a few solvers also
providing sensitivities (\emph{8}). Learning-based extractors (\emph{2,
7}) shorten an extraction to a single network inference, but they learn
the solver\textquotesingle s answers (Fig. 1b). Every new class of
structures therefore first needs labels generated by a solver, the
predictions carry neither an error guarantee nor a physical constraint,
and real analog layouts lack even public labels. Yet a field solver can
find the potential on its own, by minimizing the electrostatic energy.

This suggests a direct idea: let a network learn from the electrostatic
energy that the solver minimizes. By the Dirichlet principle, among all
potentials that hold the conductors at their prescribed voltages, the
true potential minimizes the electrostatic energy, and this minimum
gives the capacitance. The electrostatic energy is a functional of the
potential distribution, so it can be evaluated directly for any layout
and any candidate potential, called a trial field, without knowing the
solution in advance. Pictured as a surface, with the trial field along
one direction and the layout along the other, the energy has its valley
floor at the true potential of each layout (Fig. 1c). Geometry,
materials and the equations of electrostatics are thereby unified in the
single language of the electrostatic energy, and the same energy
functional takes on three roles that resolve the three bottlenecks just
described. As a loss, it lets the network be trained without any labels.
As a readout, it turns a predicted field into capacitances, and every
total capacitance read out this way is an upper bound on the true value.
As a gradient, its derivative with respect to the layout points directly
to where each polygon should move. Training networks on physical
equations has precedents: physics-informed neural networks minimize the
residual of the field equation, the imbalance left when the prediction
is substituted into it (\emph{9}), and the approach has also been tried
for capacitance extraction (\emph{10}). Such networks, however, must be
retrained for every new problem, and their residual penalizes smooth,
large-scale errors the least, so these errors survive training and
produce most of the capacitance error (see Methods). Energy-based
training has also been used to solve partial differential equations
(\emph{11, 12}) and families of problems in mechanics (\emph{13, 14}),
and capacitance extraction suits it especially well, because the energy
minimum directly gives the capacitance we seek.

To turn this idea into a tool, we discretize each layout window into a
tetrahedral mesh, evaluate the energy of any trial field on it with
finite elements, and let a neural operator (\emph{15, 16}) learn the map
from layout to field. Once trained, the operator gives the field of a
new layout of the kind it was trained on in a single forward pass, fast
enough to keep pace with the design loop. Because the potential at any
point depends on the whole window, we adopt the Transolver (\emph{17}),
which exchanges information globally on unstructured meshes at a cost
that grows only linearly with the number of nodes (Fig. 2). We then test
the three roles of the energy in turn, starting with its effect as a
loss in controlled experiments. Its accuracy as a readout is measured on
a public benchmark in two technologies and on real analog layouts
without any labels, with the method and the architecture kept the same
throughout. Finally, we modify layouts along the gradient of the energy,
from a single wire on the public benchmark all the way to the capacitor
array of a real analog-to-digital converter.

\afterpage{\clearpage\begingroup\parindent=0pt
\noindent\makebox[\linewidth][c]{\includegraphics[width=6.299in,height=4.381in]{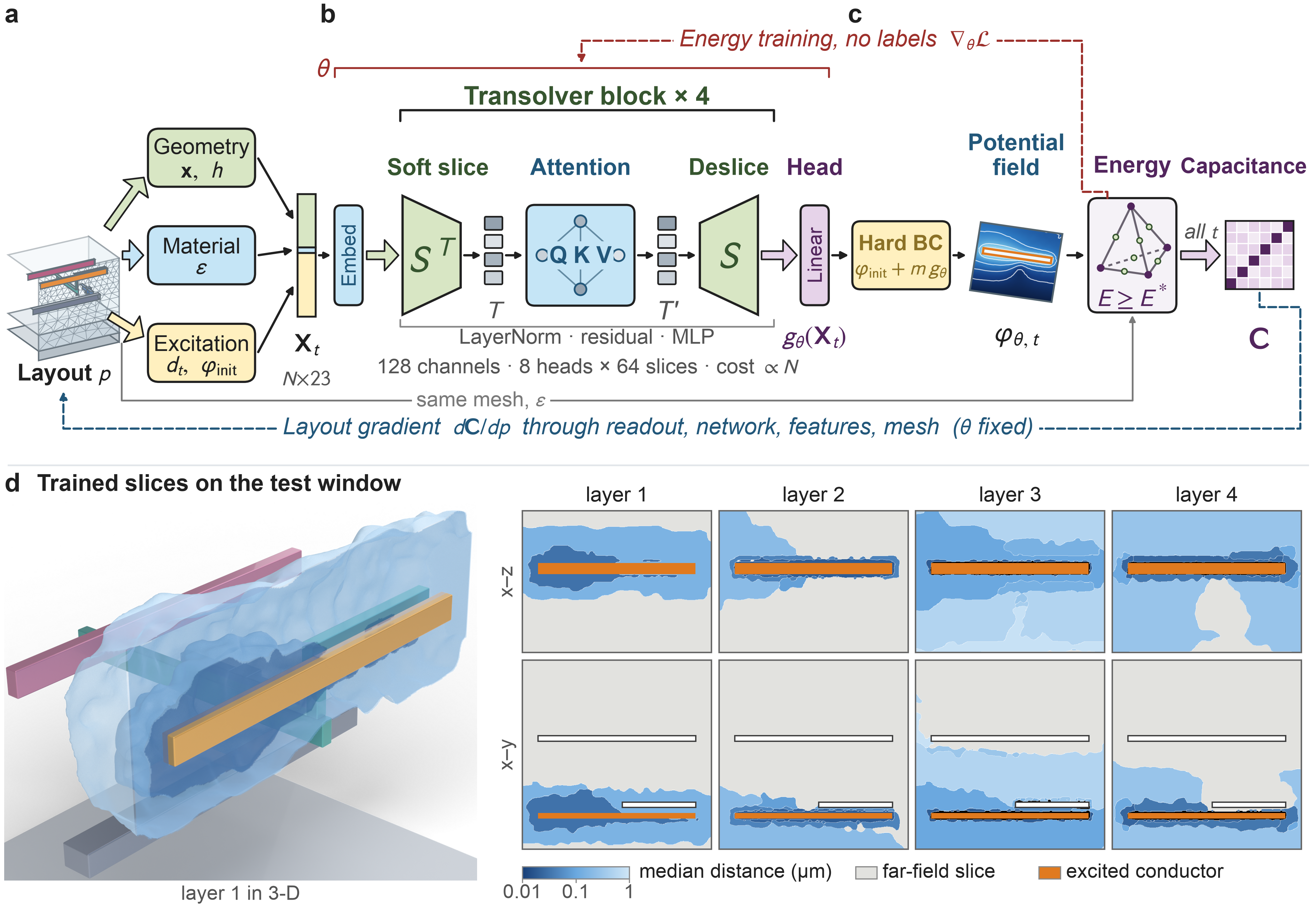}}\par\vskip 4pt

\begin{FigCaption}

Figure 2: \textbf{From layout to potential and capacitance with the
neural operator, and the structure of the slices after training.}
\textbf{(a)} Input. The real geometry of a CapBench test window, with
the excited conductor in orange, is discretized into a tetrahedral mesh
in which every node carries 23 features. \textbf{(b)} Operator. In each
of the 4 Transolver blocks, the \(N\) nodes are softly assigned to
slices, attention is applied among the slices and the result is sent
back to the nodes. \textbf{(c)} Readout. The predicted field is the
initial field plus a correction that vanishes on the conductors, so the
conductor voltages are satisfied exactly. The energy is evaluated with
quadratic elements, and the total capacitance read out is an upper
bound. The red dashed line indicates that training minimizes the energy
alone, and the blue dashed line the gradient of capacitance with respect
to a layout dimension \(p\) (Fig. 6). \textbf{(d)} Slices after training
(same window). Each node is assigned to the slice with its largest
weight, color indicates the median distance from the nodes of that slice
to the excited conductor, and gray marks the far-field slice, which
contains the most nodes. On the left is a three-dimensional view of one
attention head in layer 1, and on the right is the partition of one head
in each of layers 1 to 4 on two cuts.

\end{FigCaption}
\endgroup\FigFlowEnd}

\section{Training a neural operator on the electrostatic energy}

Consider a layout window in which conductors are embedded in a layered
dielectric (Fig. 2a). To extract the capacitance of conductor \(t\), we
set its voltage to 1 V and all other conductors to 0 V. Among all
potentials that satisfy these voltages, the true potential \(\varphi_t\)
then minimizes the electrostatic energy

\begin{equation*}
E[\varphi]=\frac12\int_\Omega\varepsilon\,|\nabla\varphi|^2\,\mathrm{d}V,\qquad C_{tt}=2E[\varphi_t],\tag{1}
\end{equation*}

\noindent where \(\varepsilon\) is the permittivity of the dielectric
stack. The coupling capacitances follow from the same set of fields (see
Methods). We train a neural operator to predict \(\varphi_t\) from the
layout, with the energy in Eq. (1) as the loss and no field-solver
solution needed in training (red dashed line in Fig. 2). Because the
true field minimizes the energy, the energy can also serve as the
readout. The total capacitance read out from any predicted field that
satisfies the conductor voltages is an upper bound, and its relative
error equals the square of the relative field error measured in the
energy norm (see Methods). Both properties, the upper bound and the
square law, carry over to a finite-element mesh, where the readout
cannot fall below the same-mesh finite-element solution and the gap
between the two comes from the operator alone. A single finite-element
solve on the same mesh therefore separates the
operator\textquotesingle s error from the discretization error of the
mesh. Finally, the energy gives the gradient. We apply automatic
differentiation to the whole computational chain from the layout
dimension \(p\) to the readout, which gives the derivative of the
capacitance with respect to the layout, \(\mathrm{d}C/\mathrm{d}p\)
(blue dashed line in Fig. 2, details in Methods).

The operator works on the meshed window. Since the potential is
determined by where the conductors are and by the dielectric around
them, each mesh node carries its own coordinates and permittivity
together with the distance and direction to the excited conductor and to
the nearest other conductor. These features depend on which conductor is
excited, so each excitation is a separate sample. The operator does not
predict the potential from scratch. We first interpolate an initial
field from the distances of each node to the conductors, so that it
satisfies all conductor voltages by construction, and the operator
predicts only a correction to it. Since the correction is forced to zero
on the conductors, the predicted field satisfies the conductor voltages
exactly whatever the network outputs, and this is what makes the readout
an upper bound. On the validation windows of the public benchmark, the
total capacitance read out from the initial field alone is about 40\%
too high, and training removes this extra energy step by step, driving
the field toward the minimum where the true field lies. The operator
outputs the potential only at the mesh vertices. If the potential varies
linearly inside each tetrahedron (linear elements), the energy computed
on a mesh of \(10^5\) nodes is still too high, so we switch to quadratic
elements, which carry one more value at the midpoint of every edge.
These midpoint values are determined by minimizing the energy for the
given vertex values, which keeps the upper bound intact (see Methods).
In this way, the loss and the readout are the same quantity, and the
operator is the only part of the pipeline that is trained (Fig. 2c).

The global dependence of the potential constrains the network
architecture. A network that passes messages only between neighboring
nodes must stack many layers before information crosses the window.
Standard attention instead lets all nodes interact pairwise, but its
cost grows with the square of the number of nodes: for \(10^5\) nodes,
each layer would need about \(10^{10}\) pairwise operations. The
Transolver (\emph{17}) strikes a balance between the two (Fig. 2b). In
each layer, it first softly assigns the \(N\) nodes to \(M\) learnable
slices and aggregates the node features within a slice into a single
token. These tokens then attend to one another, and the result is sent
back to the nodes with the same weights. Because \(M\) is fixed at 64
and is much smaller than \(N\), the cost grows linearly with the number
of nodes and is about three orders of magnitude below the cost of
pairwise attention (derivation in Methods). The mechanism acts directly
on the nodes, so it applies equally to unstructured meshes such as
tetrahedral ones. Our operator consists of 4 such layers with about 0.51
million parameters in total, and on a window of about \(10^5\) nodes,
the forward passes plus readout for all conductors take about 1 to 1.6 s
in total (Fig. 4d).

After training, the slices show a clear structure (Fig. 2d). On test
windows, each attention head actually uses only a few of its 64 slices,
and 2 to 9 of them usually suffice to cover 90\% of the nodes. In many
heads, a single slice takes the entire far field, while the remaining
ones wrap around the excited conductor like nested shells. When a
different conductor is excited, the partition changes accordingly. We
measure how closely the slice partition follows a given quantity by
normalized mutual information, and compare with an untrained network of
the same architecture and inputs. The partition follows the distance to
the excited conductor about twice as closely as in the untrained
network, and follows the dielectric layers about as closely as that
network does. In other words, the operator compresses the slowly varying
far field into a single token and spends its remaining capacity near the
excited conductor, where the field varies most sharply, just as the
structure of the electrostatic field suggests. The architecture matters
as well. Even when trained on the same energy, a point-cloud network
that performs only one global pooling fails to learn an accurate field
(Fig. 3a).

\afterpage{\clearpage\begingroup\parindent=0pt
\noindent\makebox[\linewidth][c]{\includegraphics[width=5.605in,height=6.942in]{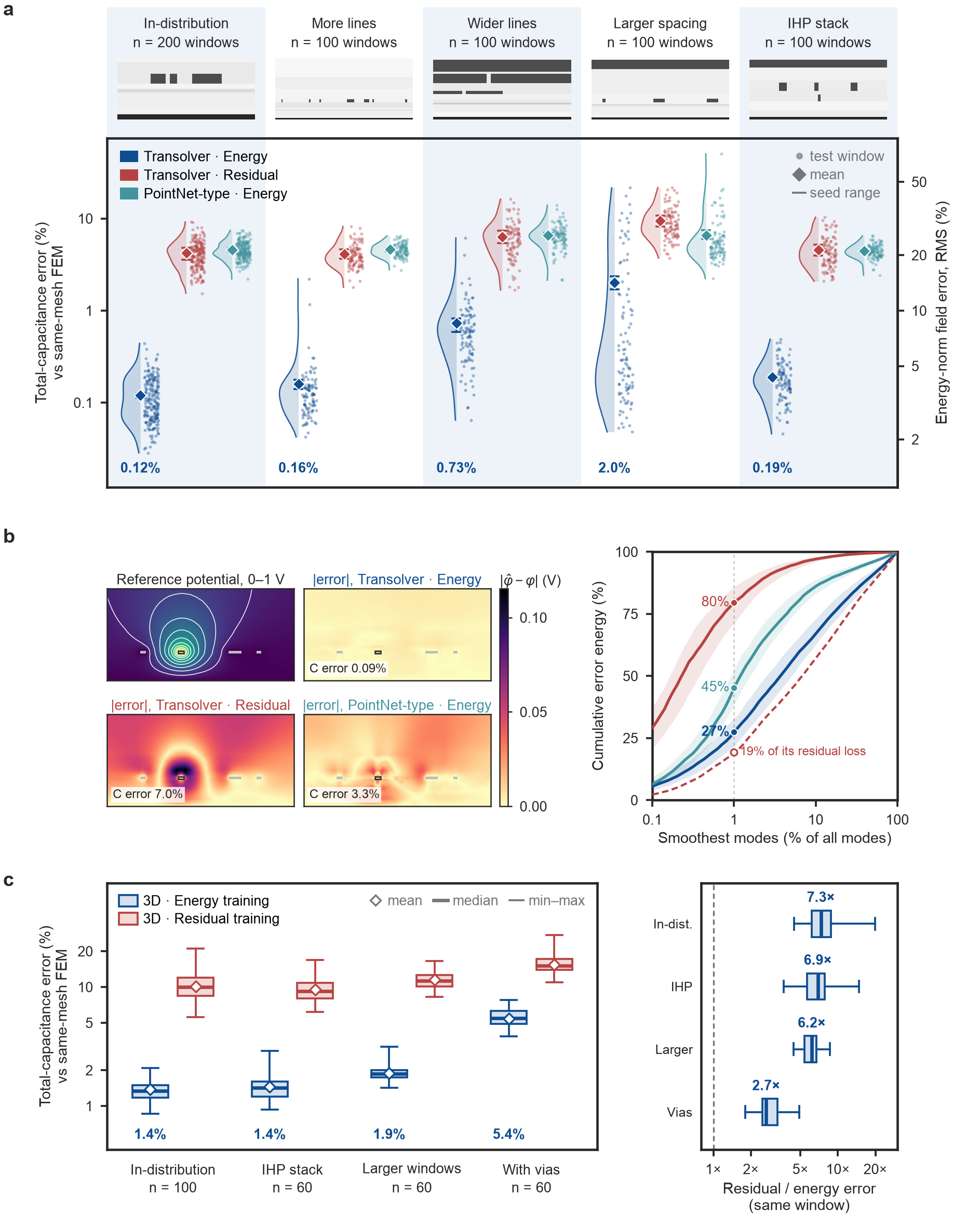}}\par\vskip 4pt

\begin{FigCaption}

Figure 3: \textbf{Energy training versus residual training.}
\textbf{(a)} Results on two-dimensional interconnect cross-sections for
five test sets, with an example cross-section of each test set shown on
top. The three colors are the energy-trained Transolver, the same
Transolver trained on the residual, and the energy-trained point-cloud
network. Each point is one test window, diamonds are means over all
windows, and error bars are the range across the three seeds. The left
axis is the error of the total capacitance relative to the same-mesh
finite-element solution, and the right axis the corresponding field
error (right axis =\(\sqrt{100\text{ left axis}}\)). \textbf{(b)} The
error of residual training is concentrated in the smoothest modes. On
the left are the reference potential and the absolute errors of the
three models on an in-distribution test window. On the right, the error
energy is accumulated over the modes from smooth to oscillatory, where
solid lines are medians over 200 in-distribution windows, bands are
interquartile ranges, and the red dashed line is the accumulation of the
residual model\textquotesingle s own loss over these modes. \textbf{(c)}
Results on our own three-dimensional interconnect windows. On the left
are the error distributions of the test sets, with diamonds and the
numbers at the bottom giving the means. On the right is the ratio of the
residual-training error to the energy-training error on the same window,
with medians given as numbers.

\end{FigCaption}
\endgroup\FigFlowEnd}

\section{Energy alone trains an accurate field}

We first test the energy as a training loss on a two-dimensional problem
(Fig. 3). The data are interconnect cross-sections in the open-source
SKY130 technology (\emph{18}), each containing three to five wires above
a ground plane, with the thickness and permittivity of every dielectric
layer randomly perturbed within a given range. As a control, we use the
residual loss common in physics-informed neural networks. It has the
same minimizer as the energy loss but is far less sensitive to smooth,
large-scale errors (see Methods), so residual training tends to leave
such errors behind, and they pass directly into the capacitance. We
train three models, an energy-trained Transolver, the same Transolver
trained on the residual, and an energy-trained point-cloud network, so
that the first differs from the second only in the loss and from the
third only in the architecture. The point-cloud network performs a
single global pooling at its end and has the same number of parameters
as the Transolver. All three models share the same input features and
number of training steps and are each trained with three random seeds,
and all errors are measured against the same-mesh finite-element
solution (see Methods).

In Fig. 3a, the energy-trained operator clearly outperforms both
controls on all five test sets. On in-distribution test cross-sections,
its total-capacitance error is 0.12\%, whereas residual training and the
point-cloud network both stay above 4\%. Energy training is more
accurate on every single in-distribution test cross-section. Because the
relative error of the readout equals the square of the field error
(right axis of Fig. 3a), a field error of 3.5\% corresponds to a
capacitance error of only 0.12\%. The remaining four test sets depart
from the training distribution by increasing the number, the width or
the spacing of the wires, or by switching to the dielectric stack of
another technology, IHP (\emph{19}). Energy training remains the best on
each of them, and on the hardest set, with larger spacing, its error
rises to 2.0\%. The point-cloud network uses the same energy loss, yet
its error is about as large as with residual training. An accurate
operator thus needs the energy loss and, on top of it, a network able to
represent the large-scale structure of the field.

Figure 3b gives the reason, namely that the residual loss penalizes
smooth errors too weakly. In the example cross-section on the left,
residual training leaves one large, smooth offset around the excited
wire, whereas the error of energy training is close to zero everywhere.
The right panel decomposes the error into components, called modes,
ordered from smooth to rapidly varying. Measured by energy, about 80\%
of the error left by residual training sits in the smoothest 1\% of the
modes, yet these modes make up only 19\% of the loss it is trained on.
With energy training, only 27\% of the error falls in these modes.

The same conclusion holds in three dimensions. Here we generate about
500 interconnect windows in the open-source SKY130 technology for
training and another 100 for testing, each with about \(10^5\) nodes
(see Methods). With the same architecture as the operator on the public
benchmark below, energy training and residual training both use linear
elements, so that the loss is the only difference between them. The
total-capacitance error is 1.4\% for energy training and 10\% for
residual training, and energy training is more accurate on every single
test window (Fig. 3c). This gap persists on windows with the IHP stack
and on larger windows with more conductors. Windows with vias, which
appear only at test time, are the weakest case for energy training, with
an error of about 5.4\%, yet even there the error of residual training
is 2.7 times as large in the median window (Fig. 3c, right). Two and
three dimensions thus give the same result: the accuracy of the operator
depends first of all on the loss it is trained on. With the network and
the data held fixed, replacing the residual of the equation by the
energy as the loss lowers the capacitance error on the in-distribution
test set by a factor of about thirty-five in two dimensions and about
seven in three.

\section{Label-free extraction on a public benchmark}

All experiments so far used windows that we generated ourselves. We next
test the method on a public benchmark drawn from real routed designs.
CapBench (\emph{7}) cuts three-dimensional windows from routed designs
in the open-source NanGate45 and Sky130 technologies (\emph{18, 20}).
Each window typically contains a dozen or so conductors and comes with
total and coupling capacitances computed by the field solver RWCap
(\emph{5}), and a subset of the windows also has Raphael (\emph{3})
results. Supervised models use the labels of all windows in the training
split, which number in the thousands for one technology and above ten
thousand for the other. By contrast, we randomly draw only 1000 windows
from the training split and train one operator from scratch for each
technology. Training relies on the energy alone, and we always report
the model at the end of training (see Methods). The mesh density is set
on 100 windows put aside from the test split (see Methods). For each
technology, we train three random seeds and report all results on the
remaining test windows, about 5000 windows with 65,000 conductors (Table
1).

Without any labels, the operator reaches total-capacitance errors of
0.90\% and 0.89\% relative to RWCap on the two technologies, and lower
errors still relative to Raphael (Table 1). Figure 4a places it next to
the supervised models reported with the benchmark. Among these, the best
is ResNet-50, which uses the labels of all windows in the training split
and reaches 3.86\% and 1.75\%, whereas we use only about one-sixth and
one-fourteenth of those windows and read no labels. The dashed line in
the figure marks the disagreement between the two solvers, RWCap and
Raphael, and the operator\textquotesingle s error sits at the same
level. Beyond total capacitance, the operator also returns the coupling
capacitances, which the benchmark models do not predict, with a relative
error of about 1.9\% that decreases as the coupling becomes stronger
(Fig. 4c). Across all 65,000 conductors and all three seeds, the
total-capacitance readout never falls below the same-mesh finite-element
solution: the upper bound holds everywhere.

\begin{TabCaption}

Table 1: Results on the held-out CapBench test set

\end{TabCaption}

{\small\linespread{1}\selectfont\renewcommand{\arraystretch}{1.2}
\setlength{\LTleft}{0pt}\setlength{\LTright}{0pt}
\par\noindent
\begin{tabular}{>{\raggedright\arraybackslash}p{\dimexpr 0.3750\linewidth-2\tabcolsep\relax}>{\raggedright\arraybackslash}p{\dimexpr 0.2750\linewidth-2\tabcolsep\relax}>{\raggedright\arraybackslash}p{\dimexpr 0.1750\linewidth-2\tabcolsep\relax}>{\raggedright\arraybackslash}p{\dimexpr 0.1750\linewidth-2\tabcolsep\relax}}
\toprule
 & \textbf{Labels used in training} & \textbf{NanGate45} & \textbf{Sky130} \\
\midrule
\textbf{This work (energy only), vs RWCap} & 0 & \textbf{0.90\%} (0.896--0.902) & \textbf{0.89\%} (0.881--0.898) \\
\textbf{This work (energy only), vs Raphael} & 0 & \textbf{0.36\%} (0.359--0.364) & \textbf{0.79\%} (0.777--0.800) \\
ResNet-50 (\emph{7}) & all windows of the training split & 3.86\% & 1.75\% \\
Point-cloud Transformer (\emph{7}) & all windows of the training split & 7.41\% & 6.78\% \\
Graph attention network (\emph{7}) & all windows of the training split & 14.7\% & 10.2\% \\
This work, maximum error of a single conductor (vs RWCap) &  & 5.0--5.7\% & 14.3--17.5\% \\
This work, coupling-capacitance error (relative to the coupling itself) &  & 1.86\% & 1.89\% \\
This work, coupling-capacitance error (relative to the larger total capacitance) &  & 0.103\% & 0.096\% \\
Same-mesh quadratic FEM, vs RWCap & --- & 0.62\% & 0.56\% \\
Same-mesh quadratic FEM, vs Raphael & --- & 0.26\% & 0.32\% \\
Excess of our readout over the same-mesh FEM & --- & 0.34\% & 0.41\% \\
RWCap vs Raphael (test conductors with both labels) & --- & 0.64\% & 0.43\% \\
\bottomrule
\end{tabular}\par}

\begin{TabNote}

Note: The total-capacitance error is the mean absolute relative error
pooled over all test conductors. Our numbers are means over three
training seeds, with the range across seeds in parentheses. For the
maximum error of a single conductor, we give the range over the three
seeds. Coupling capacitances are evaluated only on the pairs listed by
RWCap, namely those not below 1\% of the larger of the two total
capacitances. The supervised numbers are taken from (\emph{7}). They are
computed on that work\textquotesingle s own test split, with the best
epoch selected on the evaluation set according to its public code, and
the best depth of the point-cloud Transformer differs between the two
technologies. The lower part of the table lists the differences between
reference solutions and between the FEM and the reference solutions.

\end{TabNote}

\afterpage{\clearpage\begingroup\parindent=0pt
\noindent\makebox[\linewidth][c]{\includegraphics[width=6.299in,height=6.620in]{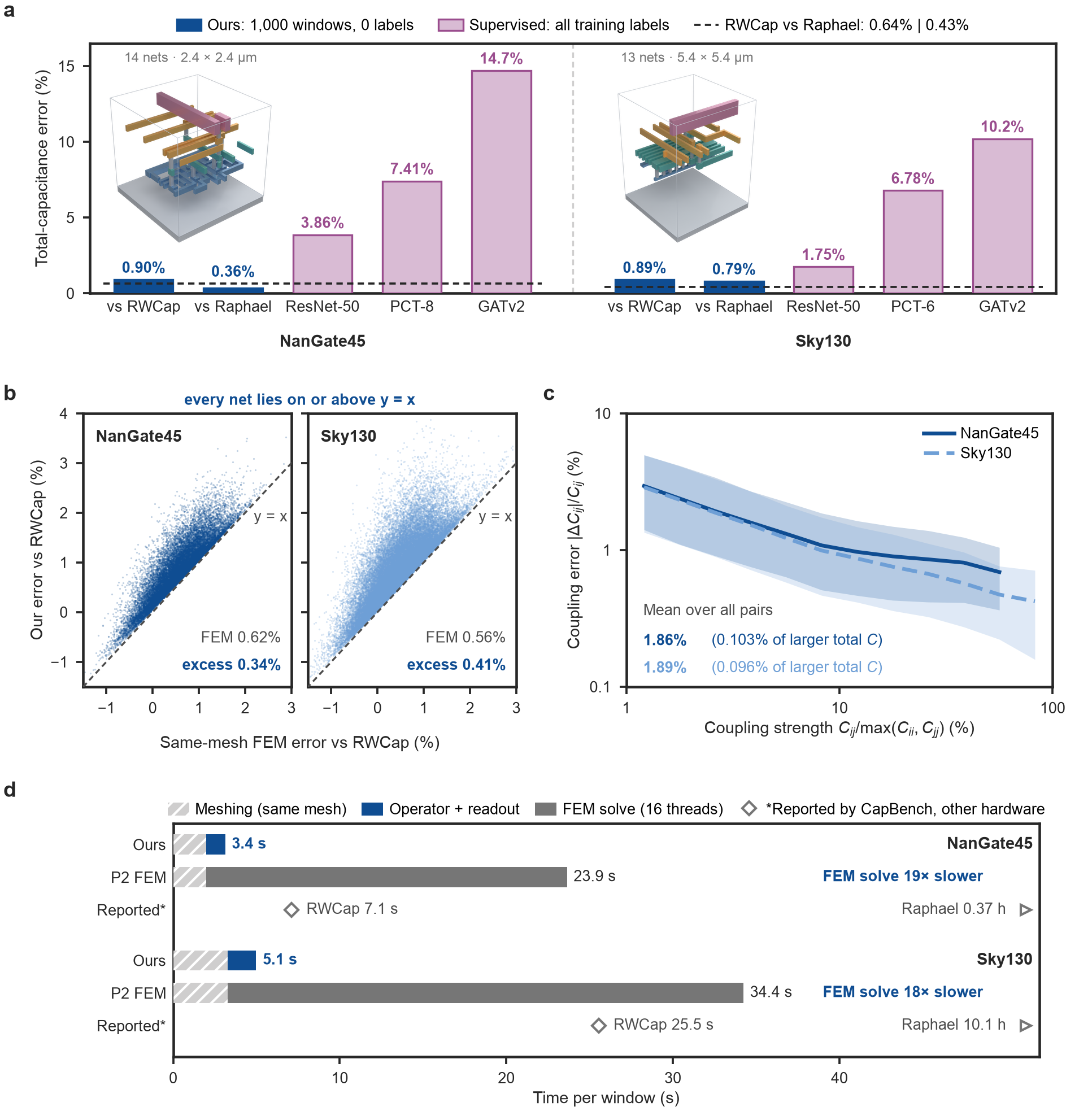}}\par\vskip 4pt

\begin{FigCaption}

Figure 4: \textbf{Label-free capacitance extraction on the public
benchmark CapBench.} \textbf{(a)} Total-capacitance error for NanGate45
on the left and Sky130 on the right. Blue is the operator of this work,
purple shows the supervised models reported by CapBench, the best one
for each of three input representations, and the black dashed line is
the difference between RWCap and Raphael. Two three-dimensional views
show one real test window for each technology. \textbf{(b)} Where the
error comes from. Each point is one test conductor, with the signed
errors of the same-mesh quadratic finite-element solution and of the
operator, both relative to RWCap, on the horizontal and vertical axes.
All conductors lie on or above the dashed line y = x, and the vertical
distance of a point from this line is the operator\textquotesingle s
excess. The axes show only the range that holds most conductors, which
leaves 1 NanGate45 conductor and 43 Sky130 conductors outside the plot,
and these conductors are still included in every statistic. \textbf{(c)}
Relative error of the coupling capacitance as a function of coupling
strength, where lines are medians within each strength bin and bands are
interquartile ranges. \textbf{(d)} Time per window (median). Hatched
segments are meshing, blue is feature construction, operator and readout
(on a GPU), and dark gray is the finite-element solve on the same mesh
(16 CPU threads), while the factors on the right compare the solve parts
only. The row marked * gives the reference-solver times reported by
CapBench, measured on different hardware and shown for order of
magnitude only.

\end{FigCaption}
\endgroup\FigFlowEnd}

More than half of this 0.9\% error comes from the mesh and the reference
solutions. In Fig. 4b, each point is one conductor, plotted with the
error of the same-mesh finite-element solution on the horizontal axis
and the operator\textquotesingle s error on the vertical axis, both
relative to RWCap. Because the readout is an upper bound on the
finite-element solution, every point lies on or above the diagonal, and
the distance of a point from the diagonal is what the operator adds,
0.34\% and 0.41\% on average. This is smaller than the disagreement of
0.64\% and 0.43\% between the two solvers, RWCap and Raphael. The
remaining error comes from the finite-element mesh and from the bias in
the reference solutions, as on NanGate45, where RWCap is on average
about 0.6\% below Raphael.

Extraction takes only seconds per window (Fig. 4d). Including meshing,
the median time is 3.4 s and 5.1 s, of which the operator and the
readout account for only about one-third. By comparison, solving the
quadratic finite-element problem directly on the same mesh takes about
19 and 18 times as long as the operator (the operator runs on a GPU and
the finite elements on 16 CPU threads, with meshing counted separately).
Together, these results establish the energy as a readout. On the public
benchmark, where labels are plentiful and supervised methods fare best,
the operator uses no labels and still reaches an accuracy on the scale
of the disagreement between two field solvers, its readout is an upper
bound everywhere, and the sources of its error are separated by the
energy alone.

\section{Real analog layouts without labels}

The windows of CapBench contain only interconnect wires, and the
dielectric is layered. Layouts drawn by analog designers look very
different. The gates, sources and drains of transistors are packed
together with several layers of metal routing into a region a few
micrometers across, nitride spacers wrap the gates, and the dielectric
is no longer layered (Fig. 5a). No public labels exist for such layouts,
so a supervised method would first need a field solver to compute the
capacitances of every training window. Our loss, by contrast, requires
only two inputs, the conductor geometry given by the layout and the
permittivity given by the technology file. A spacer, whatever its shape,
is just one more region with its own permittivity in the energy
integral. From the benchmark to real layouts, the loss, the readout and
the architecture therefore stay the same as in the previous section, and
only the geometry of the windows changes.

\afterpage{\clearpage\begingroup\parindent=0pt
\noindent\makebox[\linewidth][c]{\includegraphics[width=6.299in,height=3.976in]{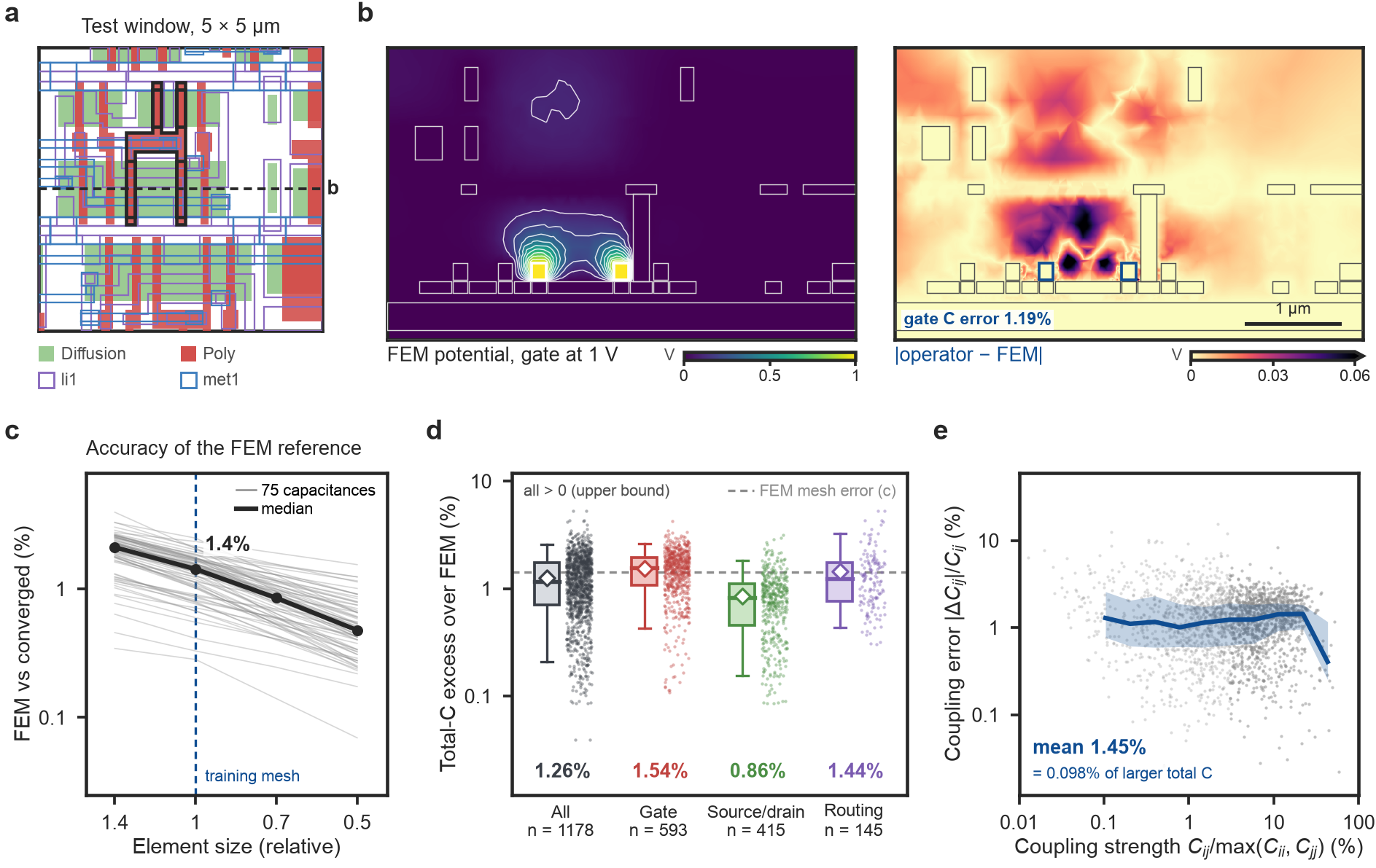}}\par\vskip 4pt

\begin{FigCaption}

Figure 5: \textbf{Capacitance extraction on unlabeled real analog
layouts.} \textbf{(a)} Top view of the layout of one test window of side
5 µm, taken from a SKY130 analog design in Tiny Tapeout. The black frame
marks the gate excited in (b) and the dashed line the position of the
cut in (b). \textbf{(b)} Vertical cut of this window along the dashed
line. The left panel shows the potential of the same-mesh finite-element
solution with the gate at 1 V, and the right panel the absolute
difference between the operator and the finite-element solution.
\textbf{(c)} Accuracy of the reference. As the mesh is refined step by
step on 5 real windows, thin lines show the deviations of the individual
capacitances from their extrapolated converged values and the thick line
their median, with the mesh used for training marked by the blue dashed
line. \textbf{(d)} Excess of the total capacitance of each conductor of
the test set over the same-mesh finite-element solution (206 windows,
1178 conductors). Gates are in red, sources and drains in green, routing
in purple and all conductors in dark gray, white diamonds and the
numbers at the bottom are means, and the gray dashed line is the median
mesh error of the finite elements from (c). \textbf{(e)} Relative error
of the 3311 coupling capacitances as a function of coupling strength,
where the blue line is the median within each strength bin and the band
is the interquartile range.

\end{FigCaption}
\endgroup\FigFlowEnd}

We use analog designs in the SKY130 technology from the open-source
tapeout project Tiny Tapeout (\emph{21}). They come from different
designers and include 193 designs, of which 143 pass the design-rule
checks of two tools, Magic (\emph{22}) and KLayout (\emph{23}), with no
violation. Windows of this kind never appear in the training on the
public benchmark, so the operator needs fine-tuning or retraining, and
we choose to train from scratch, which makes the results of this section
independent of any training on the public benchmark. After grouping
designs with identical or highly similar layouts into one project, we
split the data by project into training, validation and test parts with
82, 10 and 25 projects. In each design, we cut windows of side 5 µm
centered on transistors and keep all metal layers inside them, which
gives 1218 windows in total, 854 of them used for training. Within a
window, each electrical net is one conductor, and a channel conductor
under the gates takes up the intrinsic gate capacitance that belongs to
the device (see Methods). Training uses no labels and is repeated with
three random seeds.

Since no external labels exist here, we compare the
operator\textquotesingle s readout with the same-mesh finite-element
solution. Figure 5a,b shows one test window, in which the gate of the
transistor at the center of the window is excited. In Fig. 5b, the left
panel shows the finite-element potential and the right panel shows how
the operator differs from it, with a difference close to zero almost
everywhere and small patches of deviation only near the gate. The total
capacitance read out for this gate is 1.19\% above the finite-element
solution.

To check the accuracy of the finite-element solution, we refine the
mesh. When the mesh is refined step by step on 5 real windows, all
capacitances decrease monotonically and converge. On the mesh used for
training, the finite-element solution lies a median of 1.4\% above the
extrapolated converged value (Fig. 5c). As for the solver, it differs
from Raphael by about 0.3\% on the public benchmark (Table 1). The
finite-element solution used as the reference here can therefore be
trusted.

On 206 test windows from the 25 test projects (see Methods), the total
capacitance read out by the operator is on average only 1.26\% above the
same-mesh finite-element solution. In Fig. 5d, each point is one
conductor, 1178 in total, grouped into gates, sources and drains, and
routing. All points lie above zero, so the upper bound holds for every
conductor and every seed. On average, the error that the operator adds
stays within the mesh error of the finite-element solution, shown as the
dashed line in the figure. Before training, the total capacitance read
out from the initial field alone is 9.3\% too high, and training brings
this extra energy down to about one-seventh. In analog circuits,
crosstalk arises from the coupling between conductors, so the coupling
capacitances matter as much as the total capacitance. Over 3311 coupling
pairs, the operator\textquotesingle s average error is only 1.45\%, and
it stays at this level from weak to strong coupling (Fig. 5e). These
results change little across the three seeds and on the subsets
restricted to taped-out designs or to designers who do not appear in the
training set. As a readout, the energy thus carries over from the public
benchmark to unlabeled real analog layouts, and the only thing that
changed along the way is the geometry of the windows.

\section{Modifying the layout along the gradient of the energy}

So far, we have always read the capacitance out of a given layout. In
its third role, the energy gives the gradient of capacitance with
respect to the layout, so the operator can also be used in reverse,
going from capacitance back to the polygons. We first test this gradient
on the public benchmark and then use it to modify the layout of a real
circuit. In the inset of Fig. 6a, a window from the benchmark has an
orange target line sitting between two neighboring lines on the same
layer, clearly closer to one of them. To lower its total capacitance, an
optimizer moves the line laterally using only the gradient given by the
operator, and after 7 steps the line has shifted by about 0.19 µm toward
the farther neighbor and rests at a more central position. The gray
curve in Fig. 6a is the total capacitance from a point-by-point
finite-element scan, and the short blue segments are the operator
gradients used at each step. These segments follow the curve all the way
down, and the end point lands at the valley floor, where a
finite-element check shows that the total capacitance has dropped by
5.1\%.

\afterpage{\clearpage\begingroup\parindent=0pt
\noindent\makebox[\linewidth][c]{\includegraphics[width=6.299in,height=4.056in]{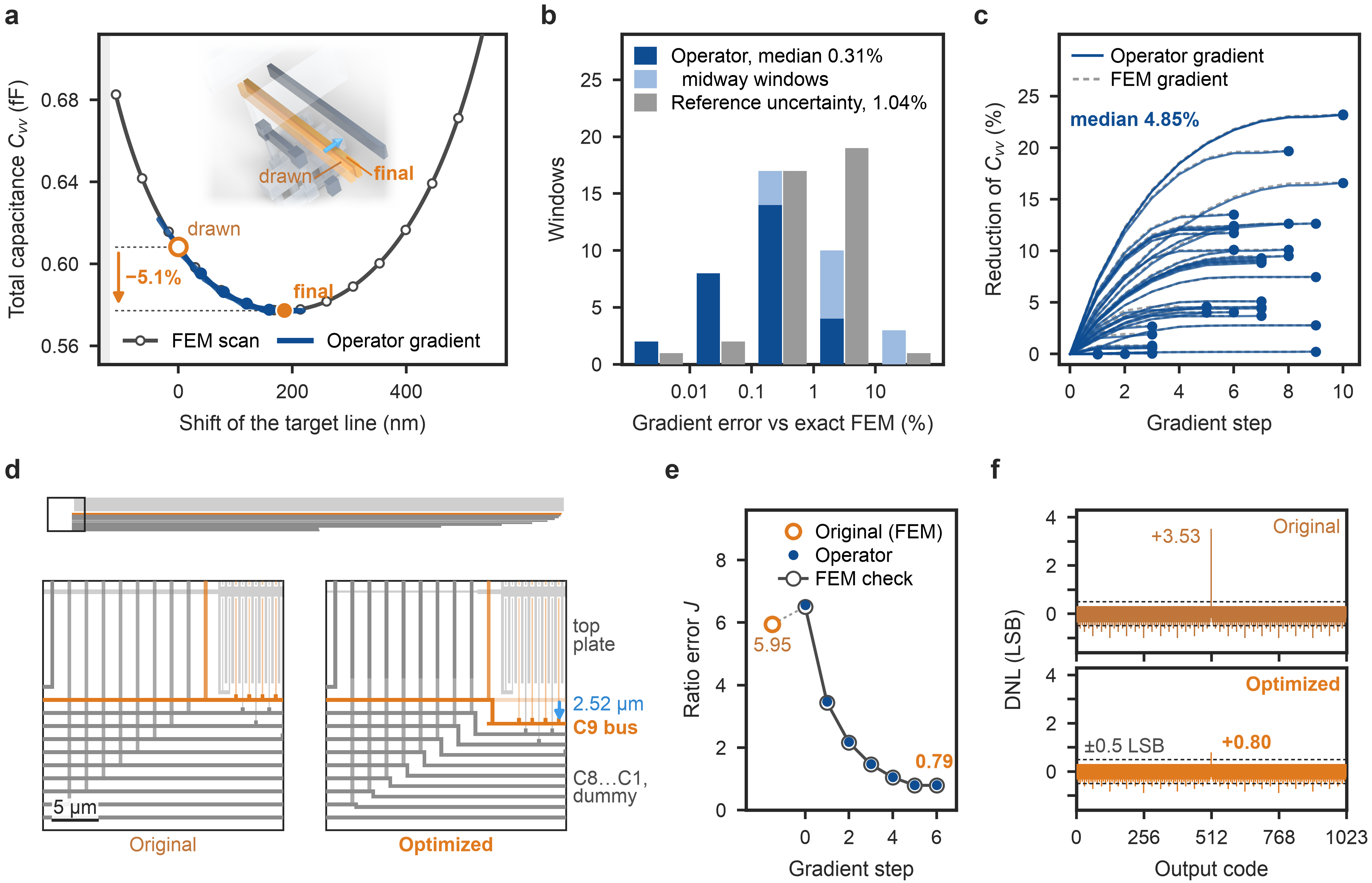}}\par\vskip 4pt

\begin{FigCaption}

Figure 6: \textbf{Modifying the layout along the
operator\textquotesingle s gradient.} \textbf{(a)} Total capacitance of
the target line as a function of wire position in one test window of the
public benchmark. The inset shows the real geometry of this window, with
the drawn position of the target line in translucent orange and its
position after 7 steps along the operator gradient in solid orange. Open
circles and the gray line are a finite-element scan, the short blue
segments are the operator gradients used by the optimizer at each step,
and the gray band on the left is the region forbidden by the
minimum-spacing rule. \textbf{(b)} Error of the gradient relative to the
exact derivative of the same-mesh finite elements on 40 test windows.
Blue is the operator\textquotesingle s gradient, and light blue marks
the windows in which the target line sits midway between its two
neighbors, where the gradient is close to zero and the relative error is
correspondingly large. Gray is the uncertainty of the reference
derivative. \textbf{(c)} Optimization on the 40 windows, with the same
optimizer using either the operator\textquotesingle s gradient (solid
blue) or the finite-element gradient (dashed gray) and the end points
verified by finite elements. \textbf{(d)} Capacitor array of an
open-source 10-bit SAR ADC, showing the left end of one row on the P
side, with the whole row as the thin strip on top. The original layout
is on the left and the optimized layout on the right. Orange is the bus
of the most significant bit C9, light orange its original position, and
the blue arrow its displacement. \textbf{(e)} Sum of squared deviations
\(J\) during the optimization (Table 2). Blue dots are the values read
out by the operator at each step, and gray circles the finite-element
checks on the same mesh. The open orange circle is the original layout,
and the dashed segment corresponds to the redrawing of the leads, which
was chosen with finite elements. \textbf{(f)} DNL of every output code
for the original layout (top) and the optimized layout (bottom), with
dashed lines at ±0.5 LSB.

\end{FigCaption}
\endgroup\FigFlowEnd}

The result is the same on more windows. Following a rule written down in
advance, we take 40 windows from the Sky130 test set, choose one target
line in each, and use the same operator as trained in the benchmark
section above (see Methods). Obtained by automatic differentiation, the
operator\textquotesingle s gradient agrees in direction with the exact
derivative of the finite-element solution on the same mesh in all 40
windows, with a median error of 0.31\%, which is smaller than the 1.04\%
uncertainty of this reference derivative (Fig. 6b). The end point
reached along this gradient also agrees with the finite-element result.
With the same optimizer driven by the operator\textquotesingle s
gradient and by the finite-element gradient in turn, the 40 pairs of
trajectories coincide (Fig. 6c), and the median reduction in capacitance
is 4.85\%. Throughout the optimization, the operator path solves no
field equation, and the median time per window is about 4.7 times
shorter.

In a real circuit, performance often depends on the ratios among a group
of capacitors, and routing parasitics change these ratios. To show that
the operator can serve real layout tuning, we take the capacitor array
of an open-source 10-bit successive-approximation analog-to-digital
converter (SAR ADC) (\emph{24}). Its accuracy depends on the binary
ratios among its ten capacitors, with the most significant bit C9 equal
to 512 unit capacitors, C8 to 256, and so on. Unit capacitors are nearly
identical, so the deviations of the ratios come from the routing, as
shown in Fig. 6d. The bottom plate of each bit is led out by a bus, and
the bus of the most significant bit (orange) lies closest to the
capacitors, so each of its unit capacitors receives more routing
parasitics than any unit capacitor of the other high bits. According to
a three-dimensional finite-element model of the whole array, the
effective weight of C9 in the original layout is 513.76, which is 1.76
unit capacitors too many, while C8 falls short by 1.46 (Table 2).

\begin{TabCaption}

Table 2: Effective weights of the bits of the capacitor array

\end{TabCaption}

{\small\linespread{1}\selectfont\renewcommand{\arraystretch}{1.2}
\setlength{\LTleft}{0pt}\setlength{\LTright}{0pt}
\par\noindent
\begin{tabular}{>{\raggedright\arraybackslash}p{\dimexpr 0.3917\linewidth-2\tabcolsep\relax}>{\raggedright\arraybackslash}p{\dimexpr 0.1500\linewidth-2\tabcolsep\relax}>{\raggedright\arraybackslash}p{\dimexpr 0.2417\linewidth-2\tabcolsep\relax}>{\raggedright\arraybackslash}p{\dimexpr 0.2167\linewidth-2\tabcolsep\relax}}
\toprule
\textbf{Bit} & \textbf{Ideal} & \textbf{Original layout} & \textbf{Optimized} \\
\midrule
C9 & 512 & 513.76 & 512.40 \\
C8 & 256 & 254.54 & 255.36 \\
C7 & 128 & 127.30 & 127.71 \\
C6 & 64 & 63.73 & 63.91 \\
C5 & 32 & 31.95 & 32.01 \\
C4 & 16 & 16.05 & 16.05 \\
C3 & 8 & 8.09 & 8.07 \\
C2 & 4 & 4.11 & 4.08 \\
C1 & 2 & 2.15 & 2.10 \\
C0 & 1 & 1.32 & 1.32 \\
Sum of squared deviations J & 0 & 5.95 & 0.79 \\
Maximum deviation & 0 & 1.76 & 0.64 \\
\bottomrule
\end{tabular}\par}

\begin{TabNote}

Note: The effective weights are given in units of the average unit
capacitor of the array, taken on the P side of the array and computed
with a three-dimensional finite-element model of the whole array. The
deviation is the effective weight minus its ideal value. ``Optimized''
denotes the layout after the design-rule violations were fixed.

\end{TabNote}

We take the sum of squared deviations \(J\) in Table 2 as the objective
and the positions of the ten buses as the variables, and let the
optimizer read only the gradient of the operator, which was first
fine-tuned without labels on arrays of this kind (see Methods). The
largest gradient component asks the bus of the most significant bit to
move away from the capacitors, and the other buses move outward in turn
under the minimum-spacing constraint. After 6 steps, the buses are
pushed to the farthest positions that the design rules and the outline
of the array allow, and the bus of the most significant bit has moved
outward by 2.52 µm (Fig. 6d). In Fig. 6e, the blue dots are the values
of \(J\) read out by the operator at each step and the gray circles are
the check values from finite elements on the same mesh, and the two
differ by about 1\%. At the end point, the operator judges that \(J\)
cannot be lowered further, and the finite-element gradient gives the
same judgment. In the end, \(J\) falls from 5.95 for the original layout
to 0.79, and the effective weights listed in Table 2 show a marked
improvement overall. After optimization, the two design-rule violations
that the original layout had in this block were removed by a single
manual adjustment.

The improved ratios show directly in the linearity of the converter. We
insert the finite-element capacitances of the two layouts into the
transfer characteristic of the converter, take all other components as
ideal, and compute the differential nonlinearity (DNL) code by code
(Fig. 6f, details in Methods). In the original layout, the DNL has a
spike of 3.53 LSB at the carry of the most significant bit, whereas
after optimization the DNL stays within 0.89 LSB for all output codes.
Counting this static nonlinearity alone, the effective number of bits
rises from 8.11 to 9.23. The DNL after optimization is still above the
±0.5 LSB commonly used in the literature (\emph{25}), and further
improvement requires changing the layout beyond the buses. With this,
the third role of the energy is established. One operator both reads
capacitance out of a layout and goes from capacitance back to the
polygons along the gradient of the energy, and it also improves the
metrics of a real circuit. All three roles marked on the surface of Fig.
1c have now been carried out: training descends along the trial field to
the valley floor, the readout takes the height of the valley floor, and
design continues the descent along the layout.

\section{Outlook}

We started from a simple fact: a field solver needs no labels, because
it finds the potential by minimizing the electrostatic energy, and the
minimum of that energy gives the capacitance. By letting a neural
operator learn the minimization of the energy in place of using the
solver\textquotesingle s output as labels, we gave the same energy three
roles. As a loss, it trains an accurate field without any labels and
clearly outperforms the residual loss. As a readout, it brings the
total-capacitance error on a public benchmark down to about 0.9\%, on
the scale of the disagreement between two field solvers, and it keeps
the same properties on unlabeled real analog layouts. As a gradient, it
lets the operator go from capacitance back to the polygons, agreeing
with the finite-element gradient on the public benchmark and improving
the capacitor ratios in the array of a real analog-to-digital converter.
Moving to a new technology takes only windows built from its technology
file and training or fine-tuning on them without labels. On the
benchmark, on real layouts and for the gradient, the operator adds no
more error than the uncertainty of the reference. On all benchmark
conductors and all real-layout conductors, the total-capacitance readout
is an upper bound.

Seen from another angle, training an operator on the energy closely
resembles amortized inference in machine learning. Variational inference
solves a separate optimization problem for every sample, whereas
amortized inference trains an encoder to output the solution directly,
with the original objective as its training objective and no correct
answers or additional labels needed. Our operator does the same thing. A
field solver minimizes the electrostatic energy separately for each
layout, whereas the operator amortizes this over a single training run,
after which each new layout takes only one forward pass. A supervised
model imitates the output of a particular solver and learns that
solver\textquotesingle s bias along with it, such as the systematic
underestimate of about 0.6\% by RWCap on NanGate45. Our operator instead
minimizes the same energy as the physics and inherits its properties: a
one-sided error, error sources that can be separated, and derivatives
tied to the field. This line of thought can be taken further.
Thomson\textquotesingle s principle, which is complementary to
Dirichlet\textquotesingle s, gives a lower bound on capacitance. A
second operator trained on it would, in principle, bound the true
capacitance from below while the first bounds it from above, giving a
guaranteed error interval without any finite-element solve.

We work on layout windows with zero-flux conditions on the side walls,
the same convention as the public benchmark, and stitching windows into
the netlist of a whole block is left to future work. How far the
operator generalizes depends on the geometries seen in training. In our
own three-dimensional experiment, windows with vias, which appear only
at test time, have an error of about 5.4\%, and the operator on the
capacitor array was first fine-tuned without labels on such structures.
The reference solutions on real layouts and on the capacitor array both
come from our own finite-element solver, which differs from Raphael by
about 0.3\% on the public benchmark, while comparisons with commercial
extraction tools and measurements on chips remain to be done. For the
capacitor array, the electrical metrics are computed from a model with
ideal components and reflect only the static nonlinearity caused by the
capacitor ratios. Finally, every excited conductor requires a separate
forward pass, and letting the operator return the potentials for all
excitations at once is a natural direction for improvement.

Although this work covers parasitic capacitance only, the method relies
on nothing more than a minimum principle. Whenever a physical problem
can be written as the minimization of some quantity, that quantity is
the loss, its minimum gives the result to be extracted, and its
derivative with respect to geometry gives the direction for design. A
steady current in a conductor minimizes the dissipated power, and
steady-state heat conduction obeys a principle of the same form, so
parasitic and thermal resistance could in principle follow the same
pipeline. In full-wave electromagnetics and transient dynamics, the
corresponding quantity is only stationary rather than minimal, which
marks the limits of the method. The design loop described in the
Introduction is inefficient because of repeated cross-language
translation: each stage hands over only values, not how those values
change with the polygons. The electrostatic energy puts geometry,
materials and electrical quantities into one language, and this work has
removed the translation at the capacitance stage. If resistance were
also given by a minimum principle of the same form, and the readouts and
gradients were passed on to a differentiable circuit simulator, the
entire chain from polygons to post-layout metrics could be
differentiated end to end, and the language boundaries inside the loop
would disappear. When a specification is then missed, the designer would
receive not just a number but also the direction in which each polygon
should move. The physics of the layout would then no longer be locked
inside the extraction tool but would become part of the model, one that
can be both read out and differentiated.

\section{Methods}

\subsection{Problem setting and properties of the readout}

A layout window \(\Omega\subset\mathbb{R}^3\) contains conductors
\(\Gamma_0,\dots,\Gamma_{n-1}\) embedded in a dielectric with
piecewise-constant permittivity,
\(\varepsilon=\varepsilon_0\varepsilon_r(\mathbf{x})\), given by the
technology stack. Following the CapBench convention, the window is
closed at the bottom by a ground plane \(\Gamma_g\), and the normal
electric flux vanishes on the remaining outer boundary \(\Gamma_N\).
Under the \(t\)-th excitation, conductor \(t\) is held at 1 V and all
other conductors at 0 V, and the potential satisfies

\begin{equation*}
\begin{aligned}&\nabla\cdot(\varepsilon\nabla\varphi_t)=0,\ \ \mathbf{x}\in\Omega;\qquad\varphi_t=\delta_{tk},\ \ \mathbf{x}\in\Gamma_k;\\&\varphi_t=0,\ \ \mathbf{x}\in\Gamma_g;\qquad\varepsilon\,\partial_n\varphi_t=0,\ \ \mathbf{x}\in\Gamma_N.\end{aligned}\tag{2}
\end{equation*}

Let
\(a(u,v)=\int_\Omega\varepsilon\,\nabla u\cdot\nabla v\,\mathrm{d}V\).
The Maxwell capacitance matrix is \(C_{tk}=a(\varphi_t,\varphi_k)\): its
diagonal entries are the total capacitances of the conductors, and the
negatives of its off-diagonal entries are the coupling capacitances
between conductors. Among all fields that satisfy the boundary
conditions of the \(t\)-th excitation, \(\varphi_t\) minimizes
\(E[\varphi]=\tfrac12a(\varphi,\varphi)\), with
\(C_{tt}=2E[\varphi_t]\), which is the Dirichlet principle.

For any field \(\hat\varphi_t=\varphi_t+\delta_t\) that satisfies the
boundary conditions, the error \(\delta_t\) vanishes on all conductors
and on the ground plane. Since \(\varphi_t\) satisfies the weak form of
Eq. (2), \(a(\varphi_t,\delta_t)=0\) for such an error, so the cross
term drops out of the expanded energy and
\(E[\hat\varphi_t]=E[\varphi_t]+\tfrac12\|\delta_t\|_E^2\), where
\(\|u\|_E^2=a(u,u)\). The total capacitance read out from this field
therefore satisfies
\((\hat C_{tt}-C_{tt})/C_{tt}=\|\delta_t\|_E^2/\|\varphi_t\|_E^2\).
Since the right-hand side is always non-negative, the readout is an
upper bound, and its relative error equals the square of the relative
field error measured in the energy norm. When \(\varphi_t\) is replaced
by the conforming finite-element solution on the same mesh, these
relations still hold, and the capacitance given by this finite-element
solution is itself an upper bound on the exact capacitance (\emph{26}),
which is what the error decomposition in the main text uses. The error
of a coupling capacitance can take either sign, but the same expansion
again removes the cross terms and gives
\(\hat C_{tk}-C_{tk}=a(\delta_t,\delta_k)\), so by the Cauchy--Schwarz
inequality its magnitude is at most the geometric mean of the errors of
the two total capacitances,
\(|\hat C_{tk}-C_{tk}|\le\big[(\hat C_{tt}-C_{tt})(\hat C_{kk}-C_{kk})\big]^{1/2}\).

\subsection{Energy loss and quadratic-element readout}

We train the operator on mini-batches \(\mathcal{B}\) made up of windows
\(w\) and their excitations \(t\), with the loss

\begin{equation*}
\mathcal{L}(\theta)=\frac{1}{|\mathcal{B}|}\sum_{(w,t)\in\mathcal{B}}\frac{E_w[\varphi_{\theta,t}]}{E_w[\varphi^{\mathrm{init}}_{w,t}]},\tag{3}
\end{equation*}

\noindent where \(\varphi_{\theta,t}\) is the field predicted by the
operator and \(\varphi^{\mathrm{init}}_{w,t}\) is the initial field
defined in ``Operator''. Dividing by the energy of the initial field
brings the terms from different windows and different excitations to the
same scale, and since this denominator is independent of the network
parameters \(\theta\), it leaves the minimizer of each term unchanged.

In the two-dimensional experiments and in the energy-versus-residual
comparison on our own three-dimensional windows, the energy is evaluated
with linear elements,
\(E=\tfrac12\boldsymbol{\varphi}^{\top}\mathbf{K}\boldsymbol{\varphi}\)
with \(\mathbf{K}\) the stiffness matrix, so that the two arms differ
only in the loss. All other experiments use quadratic elements, because
on a mesh of about \(10^5\) vertices the energy computed with linear
elements still carries a sizable error. Besides its four vertex values
\(\mathbf{u}_v\), a quadratic tetrahedral element has six edge-midpoint
values \(\mathbf{w}\). Since the operator outputs the potential only at
the vertices, we determine the midpoint values by minimizing the energy
for the given vertex values (static condensation) (\emph{27}), which
gives the condensed energy

\begin{equation*}
E_c(\mathbf{u}_v)=\min_{\mathbf{w}}\ \frac12[\mathbf{u}_v;\mathbf{w}]^{\top}\mathbf{K}^{(2)}[\mathbf{u}_v;\mathbf{w}],\tag{4}
\end{equation*}

\noindent where the midpoints lying on conductor surfaces are fixed to
the corresponding Dirichlet values. \(E_c\) is the energy of a quadratic
field that satisfies the boundary conditions, so the upper bound is
preserved. It serves as both the loss and the readout, and we read the
capacitances out from the completed quadratic vectors,
\(\hat C_{tk}=\mathbf{u}_t^{\top}\mathbf{K}^{(2)}\mathbf{u}_k\), all in
double precision. By the envelope theorem, backpropagation during
training can bypass the inner minimization, and we solve the inner
system with the Jacobi-preconditioned conjugate-gradient method.

\subsection{Operator}

The operator \(g_\theta\) maps the features of all nodes under one
excitation, \(\mathbf{X}_t\in\mathbb{R}^{N\times23}\), to a correction
of the potential at each node, and the predicted field is

\begin{equation*}
\varphi_{\theta,t}=\varphi^{\mathrm{init}}_t+\mathbf{1}_{\mathrm{free}}\odot g_\theta(\mathbf{X}_t),\qquad \varphi^{\mathrm{init}}_t=\frac{d_t^{-2}}{\sum_j d_j^{-2}},\tag{5}
\end{equation*}

\noindent where \(\varphi^{\mathrm{init}}_t\) is the initial field (the
lifting of the boundary conditions in finite-element terms), \(d_j\) is
the distance from the node to conductor \(j\) (the ground plane counts
as a conductor), and \(\mathbf{1}_{\mathrm{free}}\) is 0 on conductor
nodes and 1 on all other nodes. The initial field satisfies the boundary
conditions of the excitation and the correction vanishes on conductor
nodes, so the properties of the readout in ``Problem setting and
properties of the readout'' hold for every prediction. We initialize the
output layer to zero, so training starts from the initial field.

For \(g_\theta\) we use a Transolver (\emph{17}) with 4 layers, width
\(C=128\), 8 attention heads and \(M=64\) slices per head, about 0.51
million parameters in total. Each layer first softly assigns the nodes
to the slices, then aggregates the nodes within each slice with these
weights into one token, applies multi-head attention among the tokens,
and finally sends the result back to the nodes with the same weights,

\begin{equation*}
\begin{aligned}&w_{ij}=\operatorname{softmax}_j\!\left(\mathbf{x}_i^{\top}\mathbf{a}_j/\tau\right),\qquad \mathbf{z}_j=\frac{\sum_{i}w_{ij}\,\mathbf{x}_i}{\sum_{i}w_{ij}},\\&\{\mathbf{z}'_j\}=\mathrm{MHA}\big(\{\mathbf{z}_j\}\big),\qquad \mathbf{x}'_i=\sum_{j}w_{ij}\,\mathbf{z}'_j,\end{aligned}\tag{6}
\end{equation*}

\noindent where \(\mathbf{x}_i\in\mathbb{R}^{C}\) is the feature of the
\(i\)-th node, \(i=1,\dots,N\), \(j=1,\dots,M\), \(\mathbf{a}_j\) is the
slice projection and \(\tau\) is a temperature. The computation per
layer totals \(O\big(NC(M+C)+M^2C\big)\), which is linear in \(N\),
whereas attention applied directly to all nodes would cost \(O(N^2C)\).

\subsection{Training and hyperparameter selection}

With the exception of the operator on the capacitor array (``Ratio
optimization of the capacitor array''), we train all operators from
random initialization with AdamW (\emph{28}) and a one-cycle
learning-rate schedule (\emph{29}). Training, hyperparameter selection
and checkpoint selection all rely on label-free quantities, namely the
energy and the finite-element solution that we compute ourselves on the
same mesh. We fix the training length before training, always report the
last checkpoint, and use values on validation windows for monitoring
only. Hyperparameters are selected on short training runs. For the
two-dimensional experiments and our own three-dimensional windows, we
look at the energy on validation windows. For CapBench, we look at the
excess of the readout over the same-mesh finite-element solution on
validation windows, and the real-layout experiment reuses the network
and settings of CapBench. The two-dimensional, CapBench and real-layout
experiments are each trained with three random seeds, and we report the
mean and the range of the three.

\subsection{Controls}

Residual training uses the same network, inputs, initial field and
linear-element discretization as energy training and replaces only the
loss. The new loss is the sum of squares of the residual on the free
nodes, \(\mathbf{r}=(\mathbf{K}\varphi)_{\mathrm{free}}\). Its minimizer
is also the same-mesh finite-element solution, as for the energy loss,
and the two differ in how they weight the errors. With
\(\mathbf{K}_{ff}\) the block of \(\mathbf{K}\) on the free nodes,
expanding the error \(\mathbf{e}=\varphi-\varphi^{*}\) in its
eigenvectors as \(\mathbf{e}=\sum_kc_k\mathbf{v}_k\), with eigenvalues
\(\lambda_k\), gives

\begin{equation*}
E[\varphi]-E[\varphi^{*}]=\tfrac12\sum_k\lambda_kc_k^2,\qquad\|\mathbf{r}\|^2=\sum_k\lambda_k^2c_k^2.\tag{7}
\end{equation*}

For unit voltage, the energy difference equals half the error of the
total capacitance, so the energy loss weights each error component
exactly as the capacitance error does, whereas the residual multiplies
the weight of each component by a further factor \(\lambda_k\). Since
small eigenvalues correspond roughly to spatially smooth, large-scale
errors, the errors to which the residual is least sensitive are the ones
that weigh most in the capacitance error. The error spectrum in Fig. 3b
collects this expansion over the 200 windows of the two-dimensional
in-distribution test set.

For residual training, we select the scaling form, normalization,
learning rate and gradient clipping by the same label-free criterion as
for energy training. The two-dimensional experiments also include an
energy-trained point-cloud network (\emph{30}), whose input features,
initial field, loss and number of optimization steps are the same as for
the Transolver, so that only the architecture differs.

\subsection{Gradient of capacitance with respect to wire position}

The design variable is the rigid in-plane shift \(p\) of the target line
perpendicular to its routing direction, with \(p=0\) the drawn layout.
When the target line moves, the mesh deforms with it: the connectivity
of the elements is kept, and the nodes move with the velocity field
\(\dot{\mathbf{r}}=\mathrm{d}\mathbf{r}/\mathrm{d}p\). For the same-mesh
finite-element solution, the potential on the conductors is fixed, and
the solution makes the energy stationary. As a result, the change of the
solution with \(p\) drops out of the first derivative, and the
derivative of capacitance reduces to the change of the quadratic-element
stiffness matrix,

\begin{equation*}
\frac{\mathrm{d}C_{tk}}{\mathrm{d}p}=\mathbf{u}_t^{\top}\frac{\partial\mathbf{K}^{(2)}}{\partial p}\mathbf{u}_k,\tag{8}
\end{equation*}

\noindent Equation (8) is the exact derivative of the discrete problem
under this mesh deformation, and we call it the reference derivative
\(g_0\). Here \(t=k=v\), where \(v\) is the target line. The field of
the operator is only approximately stationary, so its change with \(p\)
must be included in the gradient. We therefore apply forward-mode
automatic differentiation to the whole chain from the wire position
through the mesh deformation, the node features and the operator to the
condensed quadratic readout, which gives the gradient of the operator

\begin{equation*}
\hat g=\frac{\mathrm{d}\hat C_{vv}}{\mathrm{d}p}=\frac{\partial\hat C_{vv}}{\partial\mathbf{r}}\,\dot{\mathbf{r}}+\frac{\partial\hat C_{vv}}{\partial\mathbf{u}}\,\frac{\mathrm{d}\mathbf{u}}{\mathrm{d}p},\tag{9}
\end{equation*}

\noindent where
\(\mathbf{u}=\varphi^{\mathrm{init}}(\mathbf{r})+\mathbf{1}_{\mathrm{free}}\odot g_\theta(\mathbf{X}(\mathbf{r}))\)
is the vertex potential predicted by the operator. The first term is the
same as in Eq. (8), and the second term is the change of the
operator\textquotesingle s field with \(p\), which vanishes for the
finite-element solution.

The reference derivative has an uncertainty of its own, which we measure
by a central difference with remeshing. We shift the target line by
\(\pm h\) (\(h=0.02\) µm), mesh the geometry from scratch at each
position and solve the quadratic finite-element problem, which gives the
central difference \(D(h)\). The uncertainty is \(u=|D(0.02)/g_0-1|\).
The accuracy of the operator gradient is measured by the relative error
\(e=|\hat g/g_0-1|\).

\subsection{Moving wires along the gradient}

For evaluation, we take 40 windows at equal intervals, by a rule written
down in advance, from the Sky130 test split of CapBench, and fix the
list before any gradient comparison is seen. We reuse the seed-0 model
trained on Sky130 in the benchmark section of the Results. The target
line is a straight conductor in the window with same-layer neighbors on
both sides. Its total capacitance \(C_{vv}\) is the objective, and the
constraints are the same-layer minimum spacing and a margin to the
window boundary. The two paths use the same optimizer, a
projected-gradient method with a one-dimensional quasi-Newton step that
moves the line by at most 0.04 µm per step, and differ only in the
source of the gradient. The operator path uses \(\hat g\) and the
finite-element path uses \(g_0\). As verification, we solve the starting
point and the end point of both paths once more with quadratic finite
elements on a remeshed geometry and compute the reduction from these two
verified values.

Timings are wall-clock times with both paths running on the same machine
and the verification of the end point counted separately. Because both
paths make the same mesh preparations at every step, the factor for the
whole optimization is smaller than that for a single gradient.

\subsection{Datasets and meshing}

Table M1 lists the sizes of the four datasets, and we use same-mesh
finite-element solutions for evaluation only.

\begin{TabCaption}

Table M1: Datasets

\end{TabCaption}

{\footnotesize\linespread{1}\selectfont\renewcommand{\arraystretch}{1.2}
\setlength{\LTleft}{0pt}\setlength{\LTright}{0pt}
\par\noindent
\begin{tabular}{>{\raggedright\arraybackslash}p{\dimexpr 0.1240\linewidth-2\tabcolsep\relax}>{\raggedright\arraybackslash}p{\dimexpr 0.1488\linewidth-2\tabcolsep\relax}>{\raggedright\arraybackslash}p{\dimexpr 0.0661\linewidth-2\tabcolsep\relax}>{\raggedright\arraybackslash}p{\dimexpr 0.0579\linewidth-2\tabcolsep\relax}>{\raggedright\arraybackslash}p{\dimexpr 0.2066\linewidth-2\tabcolsep\relax}>{\raggedright\arraybackslash}p{\dimexpr 0.2645\linewidth-2\tabcolsep\relax}>{\raggedright\arraybackslash}p{\dimexpr 0.1322\linewidth-2\tabcolsep\relax}}
\toprule
\textbf{Dataset} & \textbf{Technology} & \textbf{Train} & \textbf{Val.} & \textbf{Test} & \textbf{Nodes per window} & \textbf{Meshing} \\
\midrule
2D cross-sections & SKY130, also tested on IHP & 800 & 80 & 200, plus 4 shifted sets of 100 each & \(7\times10^{3}\) to \(1.1\times10^{4}\) & Gmsh, linear triangles \\
Own 3D windows & SKY130, also tested on IHP & 499 & 40 & 100, plus 3 transfer sets of 60 each & \(6\times10^{4}\) to \(1.5\times10^{5}\) & Gmsh \\
CapBench & NanGate45, Sky130 & 1000 each & 40 each & 1507, 3434 & about \(10^{5}\) & in-house mesher \\
Real layouts & SKY130 & 854 & 122 & 242 & training-set median \(1.6\times10^{5}\), maximum \(3.9\times10^{5}\) & Gmsh \\
\bottomrule
\end{tabular}\par}

\vspace{10pt}

We build the two-dimensional windows and our own three-dimensional
windows with our own generators, and besides an in-distribution test set
there are several test sets that depart from the training distribution.
We rebuilt the CapBench training and test splits following the rule in
the benchmark source code, but could not verify window by window that
they coincide with the splits of the original authors. Training and
validation windows are drawn at random from the training part, and only
their geometry is used. Of the test part, 100 windows serve as a
development set: we set the two density parameters of the mesher after
comparing the same-mesh finite-element solutions with RWCap on these
windows, and all reported results come from the remaining test windows.

The real layouts are analog designs from the index of each shuttle
(\emph{31}) of the open-source tapeout project Tiny Tapeout (\emph{21}).
After design-rule checks with Magic (\emph{22}) and KLayout (\emph{23}),
we split them by project and wrote the split down before obtaining any
result. Windows of side 5 µm are centered on transistor channels and
keep all metal layers inside them. Of the 242 test windows, 14 have
exactly the same geometry as another test window and are counted once,
which leaves 228. The 206 of them drawn uniformly from each project form
the main test set reported in the main text, and the other 22, which
come from the draw that gives priority to windows with resistors, are
reported separately.

Each electrical net in a window is one conductor, with diffusion cut
under the gate into separate source and drain nets. Within a window, we
also merge the intrinsic channels under the gates into one channel
conductor, which absorbs the intrinsic gate capacitance. We evaluate the
electrical nets and count coupling capacitances only between them. Each
total capacitance includes the couplings to the channel conductor and to
ground, and the upper bound holds for this sum.

We mesh CapBench windows layer by layer with our own mesher and TetGen
(\emph{32}), and the other three groups of windows with Gmsh
(\emph{33}). The real-layout dataset keeps only the windows that have at
most \(4\times10^5\) nodes and mesh successfully.

\subsection{Reference solutions, error metrics and timing}

Apart from the RWCap and Raphael labels provided by CapBench, all
reference solutions come from our own finite-element solver. In the
two-dimensional experiments and on our own three-dimensional windows,
the reference uses the same linear elements as training. In the CapBench
and real-layout experiments, the reference is the same-mesh quadratic
finite-element solution, with the linear systems solved by PARDISO
(\emph{34}). On the CapBench test windows, this solver differs from
Raphael by 0.26\% (NanGate45) and 0.32\% (Sky130) on average. On real
layouts, we check the accuracy of the reference by mesh refinement (Fig.
5c).

For conductor \(t\), with \(\hat C\) the readout, \(C^{h}\) the
same-mesh finite-element solution and \(C^{\mathrm{ref}}\) the external
reference, we define

\begin{equation*}
e_t=\frac{|\hat C_{tt}-C^{\mathrm{ref}}_{tt}|}{C^{\mathrm{ref}}_{tt}},\qquad \eta_t=\frac{\hat C_{tt}-C^{h}_{tt}}{C^{h}_{tt}},\qquad e_{tk}=\frac{|\hat C_{tk}-C^{\mathrm{ref}}_{tk}|}{|C^{\mathrm{ref}}_{tk}|},\qquad \epsilon_t=\frac{\|\hat\varphi_t-\varphi^{h}_t\|_E}{\|\varphi^{h}_t\|_E}.\tag{10}
\end{equation*}

Here \(e_t\) is the error of the total capacitance relative to the
external reference, and the main text reports its mean over all
conductors. \(\eta_t\) is the part of the readout above the same-mesh
finite-element solution, called the excess, which by the upper-bound
property is always non-negative. \(e_{tk}\) is the error of a coupling
capacitance relative to itself. \(\epsilon_t\) is the field error
measured in the energy norm, used in the two-dimensional experiments and
on our own three-dimensional windows. Real layouts take the same-mesh
finite-element solution as the reference, and what is reported there is
the excess. There we evaluate coupling only on the ordered pairs
\((i,j)\) with \(|C^{h}_{ij}|>3\%\,C^{h}_{ii}\).

We measure timings on one A800 GPU and one 32-core Xeon 8358P CPU, with
the finite elements running on 16 CPU threads.

\subsection{Ratio optimization of the capacitor array}

The capacitor array is taken from an open-source 10-bit SAR ADC
(\emph{24}), with 10 binary capacitors C9 to C0 and one dummy capacitor
on each side. The capacitance \(C_k\) of bit \(k\) is the coupling
capacitance between the top plate and the bottom plate of that bit, and
we compute it by three-dimensional finite elements on the whole array.
The array is divided along its length into several windows, which are
solved separately and added up. In units of the mean unit capacitance
\(C_u=\sum_kC_k/1023\), the effective weight of bit \(k\) is
\(C_k/C_u\). Its difference from the ideal weight \(2^k\) is denoted
\(w_k\), and the objective is \(J=\sum_kw_k^2\). The variables are the
lateral positions of the ten buses, and the constraints are the minimum
spacing between buses and the outline of the array.

Starting from the seed-0 model trained on Sky130 in the benchmark
section of the Results, we fine-tune the operator without labels on
windows of such arrays, and the loss is still Eq. (3). The gradient is
the central difference of the operator readout on the same mesh, with a
step of 0.02 µm. The optimizer is a projected-gradient method with a
maximum displacement of 0.5 µm per step, which accepts a step only if
\(J\) decreases and stops when the first-order optimality condition is
satisfied. Each step evaluates only the operator, and the same-mesh
finite elements check every point separately. The drawing of the leads
at one end of the array is chosen by finite elements before the
optimization. The correction terms in \(J\) from the windows at the two
ends of the array take the finite-element values at the original bus
positions and stay fixed during the optimization.

We run the design-rule checks with Magic (\emph{22}) and KLayout
(\emph{23}) on the ADC block. For the electrical metrics, we compute the
transfer characteristic of the converter directly from the capacitances,
with ideal switches, comparator and reference, the same capacitances in
the arrays on both sides, and the DNL computed by the end-point method.

\section{References}

\begin{refs}

\refitem{1}B. Razavi, \emph{Design of Analog CMOS Integrated Circuits},
2nd ed. (McGraw-Hill Education, 2017).

\refitem{2}D. Yang, \emph{et al.}, \emph{2021 IEEE/ACM International
Conference on Computer Aided Design (ICCAD)}, pp. 1--9 (2021).

\refitem{3}Synopsys, Inc., Raphael: parasitic extraction for
interconnects,
\url{https://www.synopsys.com/manufacturing/tcad/interconnect-simulation/raphael.html}
(accessed 9 November 2026).

\refitem{4}W. Yu, X. Wang, \emph{Advanced Field-Solver Techniques for RC
Extraction of Integrated Circuits} (Springer, 2014).

\refitem{5}W. Yu, \emph{et al.}, \emph{IEEE Transactions on
Computer-Aided Design of Integrated Circuits and Systems} \textbf{32},
353 (2013).

\refitem{6}Synopsys, Inc., StarRC datasheet,
\url{https://www.synopsys.com/content/dam/synopsys/implementation&signoff/datasheets/starrc-ds.pdf}
(accessed 16 November 2026).

\refitem{7}H. R. Rodriguez, \emph{et al.}, CapBench: a multi-PDK dataset
for machine-learning-based post-layout capacitance extraction,
\emph{Proceedings of the 63rd ACM/IEEE Design Automation Conference
(DAC)}, pp. 1--7 (2026). arXiv:2604.11202.

\refitem{8}T. A. El-Moselhy, \emph{et al.}, \emph{2008 IEEE/ACM
International Conference on Computer-Aided Design (ICCAD)}, pp. 662--669
(2008).

\refitem{9}M. Raissi, P. Perdikaris, G. E. Karniadakis, \emph{Journal of
Computational Physics} \textbf{378}, 686 (2019).

\refitem{10}Y. Liu, C. Yang, \emph{2025 10th International Conference on
Electronic Technology and Information Science (ICETIS)}, pp. 447--454
(2025).

\refitem{11}W. E, B. Yu, \emph{Communications in Mathematics and
Statistics} \textbf{6}, 1 (2018).

\refitem{12}E. Samaniego, \emph{et al.}, \emph{Computer Methods in
Applied Mechanics and Engineering} \textbf{362}, 112790 (2020).

\refitem{13}M. S. Eshaghi, \emph{et al.}, \emph{Computer Methods in
Applied Mechanics and Engineering} \textbf{437}, 117785 (2025).

\refitem{14}Y. Wang, \emph{et al.}, \emph{Journal of the Mechanics and
Physics of Solids} \textbf{214}, 106682 (2026).

\refitem{15}Z. Li, \emph{et al.}, \emph{International Conference on
Learning Representations (ICLR)} (2021). arXiv:2010.08895.

\refitem{16}L. Lu, \emph{et al.}, \emph{Nature Machine Intelligence}
\textbf{3}, 218 (2021).

\refitem{17}H. Wu, \emph{et al.}, \emph{Proceedings of the 41st
International Conference on Machine Learning (ICML)}, \emph{Proceedings
of Machine Learning Research} \textbf{235}, 53681 (2024).
arXiv:2402.02366.

\refitem{18}SkyWater Technology Foundry, Google, SkyWater SKY130 PDK
documentation (open-source process design kit),
\url{https://skywater-pdk.readthedocs.io}, source repository
\url{https://github.com/google/skywater-pdk} (accessed 9 November 2026).

\refitem{19}IHP GmbH, IHP-Open-PDK: 130 nm BiCMOS open-source PDK
(SG13G2), \url{https://github.com/IHP-GmbH/IHP-Open-PDK} (accessed 9
November 2026).

\refitem{20}Nangate Inc., NanGate FreePDK45 Open Cell Library (released
through Si2, 2008).

\refitem{21}M. Venn, \emph{IEEE Solid-State Circuits Magazine}
\textbf{16}, 20 (2024).

\refitem{22}J. K. Ousterhout, \emph{et al.}, \emph{Proceedings of the
21st Design Automation Conference (DAC)}, pp. 152--159 (1984). Magic
VLSI layout tool, version 8.3.685,
\url{http://opencircuitdesign.com/magic/} (accessed 16 November 2026).

\refitem{23}M. Köfferlein, KLayout layout viewer and editor, version
0.28.16, \url{https://www.klayout.de} (accessed 16 November 2026).

\refitem{24}C. Weiser, sky130\_cw\_ip: 10-bit SAR ADC and analog
circuits for the SkyWater SKY130 process,
\url{https://github.com/efabless/sky130_cw_ip}, commit 9f21b1c (accessed
10 December 2026).

\refitem{25}N. Karmokar, R. Harjani, S. S. Sapatnekar, \emph{IEEE
Transactions on Computer-Aided Design of Integrated Circuits and
Systems} \textbf{44}, 1210 (2025).

\refitem{26}P. G. Ciarlet, \emph{The Finite Element Method for Elliptic
Problems} (SIAM, 2002).

\refitem{27}R. J. Guyan, \emph{AIAA Journal} \textbf{3}, 380 (1965).

\refitem{28}I. Loshchilov, F. Hutter, \emph{International Conference on
Learning Representations (ICLR)} (2019). arXiv:1711.05101.

\refitem{29}L. N. Smith, N. Topin, \emph{Proceedings of SPIE}
\textbf{11006}, 1100612 (2019). arXiv:1708.07120.

\refitem{30}C. R. Qi, \emph{et al.}, \emph{Proceedings of the IEEE
Conference on Computer Vision and Pattern Recognition (CVPR)}, pp.
652--660 (2017).

\refitem{31}Tiny Tapeout, Tiny Tapeout shuttle index,
\url{https://github.com/TinyTapeout/tinytapeout-index} (accessed 16
November 2026).

\refitem{32}H. Si, \emph{ACM Transactions on Mathematical Software}
\textbf{41}, 1--36 (2015).

\refitem{33}C. Geuzaine, J.-F. Remacle, \emph{International Journal for
Numerical Methods in Engineering} \textbf{79}, 1309 (2009).

\refitem{34}O. Schenk, K. Gärtner, \emph{Future Generation Computer
Systems} \textbf{20}, 475 (2004).

\end{refs}
\end{document}